\documentclass[%
 aip,
amsmath,amssymb,
preprint,%
]{revtex4-1}

\usepackage{graphicx}
\usepackage{dcolumn}
\usepackage{bm}

\usepackage[utf8]{inputenc}
\usepackage[T1]{fontenc}
\usepackage{mathptmx}
\usepackage{etoolbox}

\usepackage{subfigure}
\usepackage{listings}

\usepackage{float}

\usepackage{multirow}

\usepackage{xcolor}
\usepackage{url} 

\makeatletter
\def\@email#1#2{%
 \endgroup
 \patchcmd{\titleblock@produce}
  {\frontmatter@RRAPformat}
  {\frontmatter@RRAPformat{\produce@RRAP{*#1\href{mailto:#2}{#2}}}\frontmatter@RRAPformat}
  {}{}
}%
\makeatother
\begin{document}


\title{A Linear Eigenmode Framework for Parallel and Perpendicular Wave Dispersion in Multispecies Plasmas with Subtracted-Kappa and Subtracted-Maxwellian Distributions}
\author{Wei Bai}
\email{baiwei12@mail.ustc.edu.cn, baiweiphys@gmail.com}
\affiliation{
College of Electrical and Power Engineering, Taiyuan University of Technology, Taiyuan, 030024, China
}%

\author{Huasheng Xie}
\affiliation{Beijing VeloAlpha Technology Co. Ltd., Beijing, 100080, China}%

\date{\today}

\begin{abstract}
Kinetic waves and instabilities in collisionless space plasmas are often associated with non-Maxwellian velocity distributions. We present BO-SK, a non-iterative matrix eigenvalue solver for parallel ($\bm{k}\parallel \bm{B}_0$) and perpendicular ($\bm{k}\perp \bm{B}_0$) wave propagation in multispecies plasmas with subtracted-Kappa (SK), subtracted-Maxwellian (SM), and mixed SK-SM distributions. Such distributions provide a means of modeling non-Maxwellian features in space and laboratory plasmas, including drifting populations and loss cones. For the SK and SM components, respectively, BO-SK uses exact rational forms of the Kappa-modified plasma dispersion functions and Pad\'{e} approximations of the standard plasma dispersion function to transforms the Vlasov-Maxwell system into a linear matrix eigenvalue problem. This formulation yields multiple damped and unstable modes simultaneously, without requiring initial guesses for individual modes or iterative root searches. The accuracy and robustness of BO-SK are demonstrated through several benchmarks, including parallel Landau damping, firehose and electromagnetic ion cyclotron (EMIC) instabilities, multispecies beam instabilities, and perpendicular Bernstein waves. The BO-SK framework provides a basis for future extensions to oblique wave propagation.
\end{abstract}

\maketitle

\section{Introduction}
\label{sec1:level1} 
Nonthermal velocity distributions with pronounced power-law tails are commonly observed in collisionless space plasmas, including planetary magnetospheres and the solar wind \cite{Maksimovic2021, Sugiyama2015, Yu2025}. Such distributions are often modeled using Kappa distributions \cite{Summers1991, Lazar_Poedts2010, Scherer2020, Maksimovic2021}. Existing kinetic dispersion solvers have been developed for various Kappa distributions, including DSHARK \cite{Astfalk2015} and DIS-K \cite{López_Shaaban_Lazar_2021} for bi-Kappa (BK) distributions \cite{Maksimovic2021}, KUPDAP \cite{Sugiyama2015} and BO-KM \cite{bai2025} for Kappa-Maxwellian (KM) distributions \cite{Hellberg2002}, and BO-PBK \cite{BAI2026110281} for product-bi-Kappa (PBK) distributions \cite{bai2024, Santos2015, Shrauner_Feldman_1977, Lazar2012b}. General-purpose solvers, such as ALPS \cite{Klein2025, Verscharen2018_ALPS}, LEOPARD \cite{Astfalk2017}, and BO-Arbitrary \cite{xie2025}, can treat arbitrary velocity distributions. 
The BO-family solvers formulate the approximate dispersion relation as a linear matrix eigenvalue problem, enabling the simultaneous calculation of multiple roots without initial guesses for individual modes. However, the accuracy of BO-Arbitrary may decrease when approximating distributions with pronounced suprathermal tails, particularly at low $\kappa$ indices \cite{guo2026}. By contrast, solvers based on iterative root-finding methods require initial guesses for the complex frequency; identifying multiple modes may therefore require additional searches in the complex-frequency plane.

Recently, Summers and Stone \cite{Summers2025} introduced the subtracted-Kappa (SK) distribution as a generalization of the subtracted-Maxwellian (SM) distribution \cite{Ashour-Abdalla1978, Binbin2012, Min2025}. The SK distribution features a loss cone and an enhanced high-energy tail, reduces to the SM distribution in the limit $\kappa \rightarrow \infty$, and encompasses the BK, Bi-Maxwellian (BM) \cite{Harris1961, Dory1965} and kappa-loss-cone \cite{Summers2025, Min2025, Zenitani2023} distributions as special cases.

This motivates the development of a kinetic dispersion solver for the SK distribution. Here, we present BO-SK, a solver for wave dispersion parallel and perpendicular to the background magnetic field in multispecies plasmas with SK, SM, and mixed SK-SM distributions. By combining exact rational representations of the Kappa-modified plasma dispersion functions and Pad\'{e} approximations of the standard plasma dispersion function,  BO-SK transforms the Vlasov-Maxwell system into a linear matrix eigenvalue problem. This formulation retains the main advantage of the BO-family solvers, allowing multiple damped and unstable modes to be calculated simultaneously without requiring initial guesses. We validate the solver against several kinetic benchmarks, including parallel Landau damping, firehose instability, electromagnetic ion cyclotron (EMIC) instabilities, multispecies beam mode instabilities, and perpendicular Bernstein waves.

The remainder of this paper is organized as follows. Section \ref{sec2:level1} describes the plasma model and formulates the dielectric tensors for subtracted-type distributions. Section \ref{sec3:level1} presents the BO-SK eigenvalue method and its matrix formulation.
Section \ref{sec4:level1} presents benchmark studies of the solver. Finally, Section \ref{sec5:level1} summarizes the main results and conclusions.

\section{Plasma model}
\label{sec2:level1}
In this study, the plasma particles are described by a drift SK distribution, which is constructed as the difference between two BK distributions with the same kappa parameter but different perpendicular velocity scales. In the limit of infinitely large kappa, the SK distribution approaches the SM distribution, corresponding to a thermal plasma.

\subsection{SK and SM distribution functions}
For each plasma species $s$, the drifting SK distribution function is given by \cite{Summers2025,Paul2025,Min2025},
\begin{eqnarray}
\label{SKD}
\begin{aligned}
&f_{0s}^{\mathrm{SK}}(v_{\parallel}, v_{\perp}^2) 
= n_{0s} F_{s}^{\mathrm{SK}}(v_{\parallel}, v_{\perp}^2)
= n_{0s} \left[F_{s}^{\mathrm{BK1}}(v_{\parallel}, v_{\perp}^2) 
- F_{s}^{\mathrm{BK2}}(v_{\parallel}, v_{\perp}^2)\right], 
\\
&F_{s}^{\mathrm{BK1}}(v_{\parallel}, v_{\perp}^2) 
= \frac{1}{\pi^{3/2} \theta_{\parallel s} \theta_{\perp s}^2}
\frac{\Gamma(\kappa_{s}+1)}{\kappa_{s}^{3/2} \Gamma(\kappa_{s}-1/2)}
\left(\frac{1-\beta_s \Delta_s}{1-\beta_s}\right)
\left[1 + \frac{(v_{\parallel} - u_{dzs})^2}{\kappa_{s}\theta_{\parallel s}^2}
+ \frac{v_{\perp}^2}{\kappa_{s}\theta_{\perp s}^2}
\right]^{-\left(\kappa_{s} +1\right)},
\\
&F_{s}^{\mathrm{BK2}}(v_{\parallel}, v_{\perp}^2) 
= \frac{1}{\pi^{3/2} \theta_{\parallel s} \theta_{\perp s}^2}
\frac{\Gamma(\kappa_{s}+1)}{\kappa_{s}^{3/2} \Gamma(\kappa_{s}-1/2)}
\left(\frac{1-\Delta_s}{1-\beta_s}\right)
\left[1 + \frac{(v_{\parallel} - u_{dzs})^2}{\kappa_{s}\theta_{\parallel s}^2}
+ \frac{v_{\perp}^2}{\beta_s \kappa_{s}\theta_{\perp s}^2}
\right]^{-\left(\kappa_{s} +1\right)}.
\end{aligned}
\end{eqnarray}
The velocity components are expressed in cylindrical coordinates, $(v_x,v_y,v_z)=(v_{\perp}\cos\phi, v_{\perp}\sin\phi, v_{\parallel})$, where the subscripts $\parallel$ and $\perp$ denote the directions parallel and perpendicular to the background magnetic field, respectively, with $\bm{B}_0=B_0 \mathbf{e}_z$. 
The field-aligned drift velocity of species $s$ is defined as $u_{dzs} = \int F^{\mathrm{SK}}_{s} v_{\parallel} d\mathbf{v}$, where $F_{s}^{\mathrm{SK}}$ is normalized to unity. The parallel and perpendicular thermal velocities are given by $\theta_{\parallel s} = \left[\left(\frac{\kappa_s - 3/2}{\kappa_s}\right)\frac{2k_B T_{\parallel s}}{m_s}\right]^{1/2},$ and $\theta_{\perp s} = \left[\frac{1}{1 + \beta_s(1 - \Delta_s)}\left(\frac{\kappa_s - 3/2}{\kappa_s}\right)\frac{2k_B T_{\perp s}}{m_s} \right]^{1/2}$, respectively, with $\kappa_{s} > 3/2$. Here, $k_B$ is Boltzmann's constant, and $m_s$ is the species mass.
The temperature anisotropy for the SK distribution is defined as $A_{s}^{\mathrm{SK}} = \frac{T_{\perp s}}{T_{\parallel s}} - 1= \left[1 + \beta_s(1 - \Delta_s)\right] \frac{\theta_{\perp s}^2}{\theta_{\parallel s}^2} - 1$. 
For $\Delta_s  = 0$, and $\beta_s \to 1$, the SK distribution (\ref{SKD}) reduces to the kappa-loss-con distribution \cite{Min2025}. In the limit $\Delta_s\to1$, it recovers the standard BK distribution \cite{Maksimovic2021}, with the temperature anisotropy given by
$A_{s}^{\mathrm{BK}} = \frac{T_{\perp s}}{T_{\parallel s}} - 1 = \frac{\theta_{\perp s}^2}{\theta_{\parallel s}^2} - 1$. 
The corresponding reduced distributions in the parallel and perpendicular directions are given by,
\begin{subequations}
\begin{align}
\label{fz_SK}
F_{0s\parallel}^{\mathrm{SK}} 
&=  2\pi \int^{\infty}_0 F_{0s}^{\mathrm{SK}} v_{\perp} d v_{\perp}
=\frac{1}{\sqrt{\pi} \theta_{\parallel s}}
\frac{\Gamma(\kappa_{s}+1)}{\kappa_{s}^{3/2} \Gamma(\kappa_{s}-1/2)}
\left[1 + \frac{(v_{\parallel} -u_{dzs})^2}{\kappa_s \theta_{\parallel s}^2}  \right]^{-\kappa_s},
\\
\label{fx_SK}
\begin{split}
F_{0s\perp}^{\mathrm{SK}} &= \int^{\infty}_{-\infty} F_{0s}^{\mathrm{SK}} d v_{\parallel}
\\
&= \frac{\kappa_s-1/2}{\pi\theta_{\perp s}^2 \kappa_s}
\left[
\left(\frac{1-\beta_s \Delta_s}{1-\beta_s}\right)
\left(1 + \frac{v_{\perp}^2}{\kappa_s \theta_{\perp s}^2}  \right)^{-(\kappa_s+1/2)}
-\left(\frac{1-\Delta_s}{1-\beta_s}\right)
\left(1 + \frac{v_{\perp}^2}{\beta_s \kappa_s \theta_{\perp s}^2} \right)^{-(\kappa_s+1/2)}
\right].
\end{split}
\end{align}
\end{subequations}

In the Maxwellian limit ($\kappa_{s}\rightarrow \infty$), the SK distribution (\ref{SKD}) reduces to the SM distribution, given by,
\begin{eqnarray}
\label{SMD}
\begin{aligned}
&f_{0s}^{\mathrm{SM}}(v_{\parallel}, v_{\perp}^2) 
= n_{0s} F_{s}^{\mathrm{SM}}
= n_{0s} \left[F_{s}^{\mathrm{BM1}}(v_{\parallel}, v_{\perp}^2) 
- F_{s}^{\mathrm{BM2}}(v_{\parallel}, v_{\perp}^2)\right],
\\
&F_{s}^{\mathrm{BM1}}(v_{\parallel}, v_{\perp}^2) 
=  \frac{1}{\pi^{3/2} \tilde\theta_{\parallel s} \tilde\theta_{\perp s}^2}
\left(\frac{1-\beta_s\Delta_s}{1-\beta_s}\right)
\exp\left[-\frac{(v_{\parallel} - u_{dzs})^2}{\tilde\theta_{\parallel s}^2} \right]
\exp\left(-\frac{v_{\perp}^2}{\tilde\theta_{\perp s}^2}\right),
\\
&F_{s}^{\mathrm{BM2}}(v_{\parallel}, v_{\perp}^2) 
=  \frac{1}{\pi^{3/2} \tilde\theta_{\parallel s} \tilde\theta_{\perp s}^2}
\left(\frac{1-\Delta_s}{1-\beta_s}\right)
\exp\left[-\frac{(v_{\parallel} - u_{dzs})^2}{\tilde\theta_{\parallel s}^2} \right]
\exp\left(-\frac{v_{\perp}^2}{\beta_s \tilde\theta_{\perp s}^2}\right).
\end{aligned}
\end{eqnarray}
Here, $\tilde{\theta}_{\parallel s}$ and $\tilde{\theta}_{\perp s}$ denote the parallel and perpendicular thermal speeds, respectively, defined as $\tilde{\theta}_{\parallel s} = \left(\frac{2 k_B T_{\parallel s}}{m_s}\right)^{1/2}$ and $\tilde{\theta}_{\perp s} = \left[\frac{1}{1 + \beta_s(1 - \Delta_s)}\left(\frac{2 k_B T_{\perp s}}{m_s}\right)\right]^{1/2}$.
The corresponding reduced SM distributions in the parallel and perpendicular directions are given by,
\begin{subequations}
\begin{align}
\label{fz_SM}
f_{0s\parallel}^{\mathrm{SM}} 
&=  2\pi \int^{\infty}_0 f_{0s}^{\mathrm{SM}} v_{\perp} d v_{\perp}
=\frac{1}{\sqrt{\pi} \tilde\theta_{\parallel s}}
\exp\left[\frac{-(v_{\parallel} -u_{dzs})^2}{\tilde\theta_{\parallel s}^2}\right],
\\
\label{fx_SM}
\begin{split}
f_{0s\perp}^{\mathrm{SM}} &= \int^{\infty}_{-\infty} f_{0s}^{\mathrm{SM}} d v_{\parallel}
= \frac{1}{\pi\tilde\theta_{\perp s}^2}
\left[
\left(\frac{1-\beta_s \Delta_s}{1-\beta_s}\right)
\exp\left(-\frac{v_{\perp}^2}{\tilde\theta_{\perp s}^2} \right)
-\left(\frac{1-\Delta_s}{1-\beta_s}\right)
\exp\left(-\frac{v_{\perp}^2}{\beta_s \tilde\theta_{\perp s}^2} \right)
\right].
\end{split}
\end{align}
\end{subequations}

\begin{figure}[t]
\centering
\includegraphics[scale=0.4]{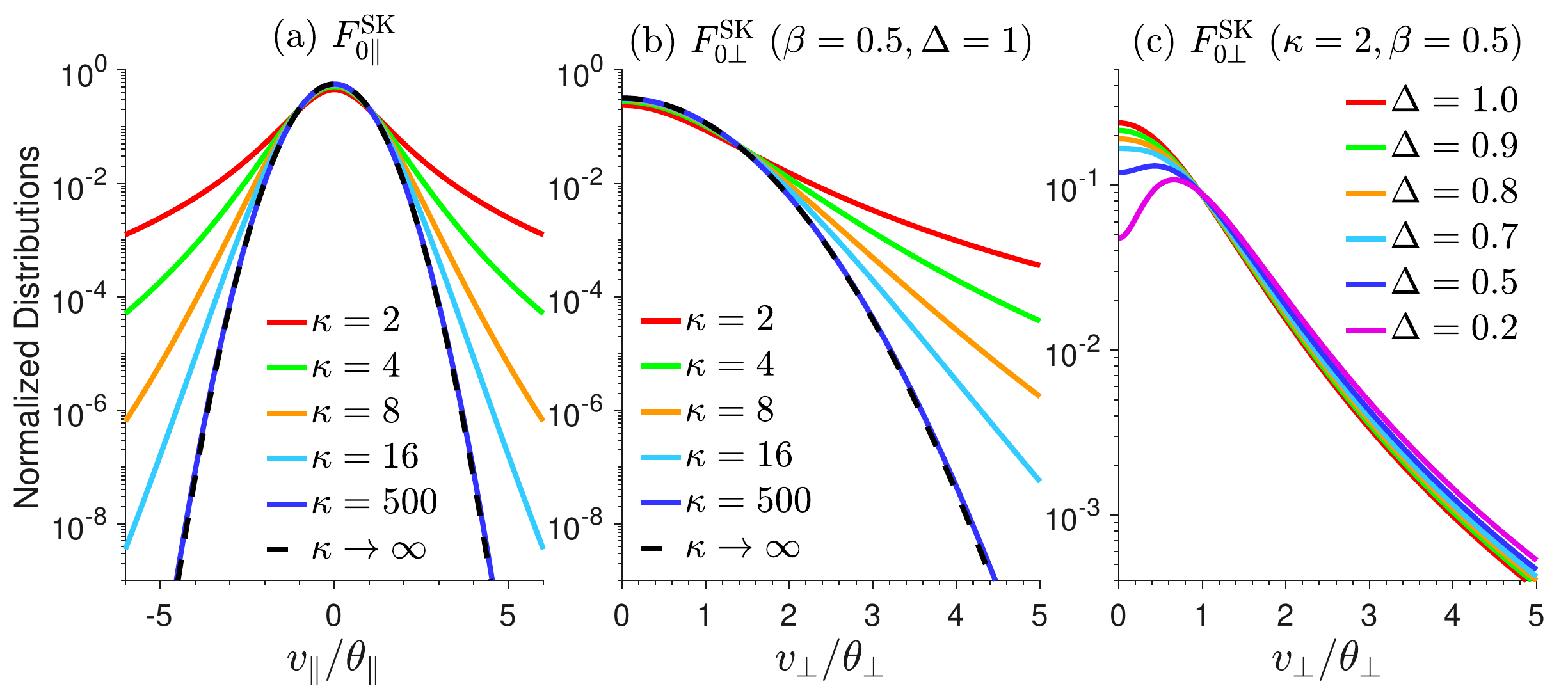}
\caption{
Normalized velocity distributions: (a) parallel and (b) perpendicular distributions for different values of $\kappa$; (c) perpendicular distributions with a loss cone for different values of $\Delta$.
}
\label{VDF1D_sk}
\end{figure}

Figure \ref{VDF1D_sk} shows the normalized velocity distributions for different parameter values. Panels (a) and (b) show the parallel and perpendicular distributions for different values of $\kappa$, respectively, while panel (c) shows the perpendicular distributions with a loss cone for different values of $\Delta$. As $\kappa$ increases, both the parallel and perpendicular distributions approach the Maxwellian distribution, becoming nearly Maxwellian at $\kappa=500$.

\subsection{Plasma dispersion functions}
For the drift SK distribution, the corresponding Kappa-modified plasma dispersion function and its derivatives are defined as \cite{Summers1991,Hellberg2002, baiwei2023, Lazar_Poedts2010},
\begin{subequations}
\label{MPDFs}
\begin{align}
\label{MPDF}
Z_{\kappa_{s}}(\xi_n) &=
\frac{\Gamma(\kappa_{s})}{\sqrt{\pi\kappa_{s}}\Gamma(\kappa_{s}-1/2)} 
\int_{-\infty}^{\infty} 
\frac{dx}{\left(x-\xi_n\right)\left(1+ x^2/\kappa_{s} \right)^{\kappa_{s}}},
 \quad \Im(\xi_n)>0,
\\
\label{dMPDF}
Z_{\kappa_{s}}^{\prime}(\xi_n) &= \frac{dZ_{\kappa_{s}}(\xi_n)}{d \xi_n} 
= \frac{\Gamma(\kappa_{s})}{\sqrt{\pi\kappa_{s}}\Gamma(\kappa_{s}-1/2)} 
\int_{-\infty}^{\infty} 
\frac{dx}{\left(x-\xi_n\right)^2\left(1+ x^2/\kappa_{s} \right)^{\kappa_{s}}},
\end{align}
\end{subequations}
where $x = (v_{\parallel} - u_{dzs})/\theta_{\parallel s}$ and $\xi_n = (\omega - k_{\parallel} u_{dzs} - n\omega_{cs})/(k_{\parallel} \theta_{\parallel s})$.
For integer $\kappa_{s}>0$, and $\xi_n \neq \pm i \sqrt{\kappa_{s}}$,  Eqs. (\ref{MPDF}) and (\ref{dMPDF}) take the following closed forms \cite{Summers1994, baiwei2023, BAI2026110281}: 
\begin{subequations}
\label{MPDF_ClosedForms}
\begin{align}
\begin{split}
\label{MPDF_ClosedForm}
Z_{\kappa_s}(\xi_n)
&= i\left(\frac{2\kappa_{s}-1}{\sqrt{\kappa_{s}}}\right)
\frac{\kappa_{s}!}{(2\kappa_{s})!} 
\sum_{l=1}^{\kappa_{s}} \frac{(\kappa_{s}+l-2)!}{(l-1)!} 
\left(\frac{2i }{\xi_n /\sqrt{\kappa_{s}}+i} \right)^{\kappa_{s}-l+1}
\\
&=i\left(\frac{2\kappa_{s}-1}{\sqrt{\kappa_{s}}}\right)
\frac{\kappa_{s}!}{(2\kappa_{s})!} 
\sum_{l=1}^{\kappa_{s}} \frac{(2\kappa_{s}-l-1)!}{(\kappa_{s}-l)!} 
\frac{(2i \sqrt{\kappa_{s}} k_{\parallel} \theta_{\parallel s})^l}{(\omega - c_{sn})^l}
= 2 k_{\parallel} \theta_{\parallel s}
\sum_{l=1}^{\kappa_{s}} \frac{b_{sl}}{(\omega - c_{sn})^l},
\end{split}
\\
\begin{split}
\label{dMPDF_ClosedForm}
Z_{\kappa_{s}}^{\prime}(\xi_n)
&= -\left(\frac{\kappa_{s}-1/2}{\kappa_{s}} \right)
\frac{\kappa_{s}!}{(2\kappa_{s})!} 
\sum_{l=1}^{\kappa_{s}} 
\left( \kappa_{s}-l+1 \right)
\frac{(\kappa_{s}+l-2)!}{(l-1)!} 
\left( \frac{2 i}{\xi_n /\sqrt{\kappa_{s}}+i} \right)^{\kappa_{s}-l+2}
\\
&= -\left(\frac{\kappa_{s}-1/2}{\kappa_{s}} \right)
\frac{\kappa_{s}!}{(2\kappa_{s})!} 
\sum_{l=1}^{\kappa_{s}} l \frac{(2\kappa_{s}-l-1)!}{(\kappa_{s}-l)!} 
\frac{(2i \sqrt{\kappa_{s}} k_{\parallel} \theta_{\parallel s})^{l+1}}{(\omega - c_{sn})^{l+1}}
= -2 k_{\parallel}^2 \theta_{\parallel s}^2
\sum_{l=1}^{\kappa_{s}} \frac{l b_{sl}}{(\omega - c_{sn})^{l+1}}.
\end{split}
\end{align}
\end{subequations}
here,
\begin{subequations}
\begin{align}
&c_{sn} = n\omega_{cs} 
+ k_{\parallel} u_{dzs} - i\sqrt{\kappa_s} k_{\parallel} \theta_{\parallel s},
\\
&b_{sl} = -\left(2\kappa_{s}-1\right)
\frac{\Gamma(\kappa_{s}+1)}{\Gamma(2\kappa_{s}+1)}
\frac{\Gamma(2\kappa_{s}-l)}{\Gamma(\kappa_s - l + 1)} 
\left(2i \sqrt{\kappa_{s}} k_{\parallel} \theta_{\parallel s}\right)^{l-1}.
\end{align}
\end{subequations}
In the Maxwellian limit ($\kappa_s\to \infty$), the Kappa-modified plasma dispersion function $Z_{\kappa_s}(\xi_n)$ reduces to the standad plasma dispersion function\cite{baiwei2023} $Z(\xi_n)$, i.e.,
\begin{subequations}
\label{maxwell_PDFs}
\begin{align}
\begin{split}
\label{maxwell_PDF}
\lim_{\kappa_s\rightarrow\infty} Z_{\kappa_s}(\xi_n)=Z(\xi_n)
= \frac{1}{\sqrt{\pi}} \int_{-\infty}^{\infty} \frac{e^{-z^2}}{z - \xi_n} dz,
\end{split}
\\
\begin{split}
\label{maxwell_dPDF}
\lim_{\kappa_s\rightarrow\infty}Z^{\prime}_{\kappa_s}(\xi_n)
=Z^{\prime}(\xi_n)
=-2[1+\xi_n Z(\xi_n)].
\end{split}
\end{align}
\end{subequations}
To formulate the dielectric tensor in matrix form and solve the corresponding eigenvalue problem, the plasma dispersion function $Z(\xi_n)$ is approximated using a Pad\'{e} $J$-pole expansion \cite{Ronnmark1983, whamp1982}, $Z(\xi_n) \approx Z_J(\xi_n) = \sum_{j=1}^J \frac{b_j}{\xi_n - c_j}$, where the coefficients $b_j$ and $c_j$ are taken from Xie et al. \cite{xie2016}. The following identities are used to simplify the subsequent algebraic calculations \cite{xie2024, xie2019}: $\sum_{j} b_j = -1$, $\sum_{j} b_j c_j = 0$, and $\sum_{j} b_j c_j^2 = -1/2$.

\subsection{Dielectric Tensor Formulation}
Although oblique propagation is the general case in magnetized plasmas, parallel ($\theta=0^{\circ}$) and perpendicular ($\theta=90^{\circ}$) propagation provide useful limiting cases. For the SK distribution, the dielectric tensors in these two limits can be expressed in rational forms, enabling the matrix eigenvalue method to determine the complete eigenvalue spectrum. These two propagation directions also exhibit distinct wave-particle resonance properties. For parallel propagation, both Landau and cyclotron resonances are possible, whereas for perpendicular propagation, only cyclotron harmonic resonances occur. 
These limiting cases also provide benchmarks for numerical validation, including field-aligned whistler and cyclotron instabilities for parallel propagation and Bernstein modes for perpendicular propagation. The corresponding dielectric tensor formulations are presented below.

\subsubsection{Dielectric tensor for parallel propagation}
For parallel propagation ($k_{\perp}=0$), the dielectric tensor elements reduce to the following forms \cite{Summers1994},
\begin{subequations}
\label{DielectricTensor_para}
\begin{align}
&\left[\begin{array}{c}
K_{\parallel 11}-1 \\
K_{\parallel 12} \\
K_{\parallel 22}-1
\end{array}
\right]
= \frac{1}{2}\sum_{s} \sum_{n=\pm1}
\frac{\omega^2_{ps}}{2\omega} \int v_{\perp} d\bm{v}
\times
\left[
\begin{array}{c}
\frac{1}{\omega - k_{\parallel}v_{\parallel} - n\omega_{cs}}
\\
\frac{in}{\omega - k_{\parallel}v_{\parallel} - n\omega_{cs}}
\\
\frac{1}{\omega - k_{\parallel}v_{\parallel} - n\omega_{cs}}
\end{array}
\right] \hat G F_{s},
\\
&\begin{array}{c}
K_{\parallel 33}-1
\end{array}
= \sum_{s} \frac{\omega^2_{ps}}{\omega} \int d\bm{v}
\begin{array}{c}
\frac{v_{\parallel} \left(\partial F_{s}/ \partial v_{\parallel}  \right)}{\omega - k_{\parallel}v_{\parallel}} 
\end{array},
\end{align}
\end{subequations}
where $\omega_{cs} = q_s B_0/m_{s}$ and $\omega_{ps} =\sqrt{n_{0s} q_{s}^2/(\epsilon_0 m_{s}})$ are the gyrofrequency and plasma frequency of species $s$, respectively.
The anisotropy operator is defined as
$\hat G = \left(1 - \frac{k_{\parallel} v_{\parallel} }{\omega}\right)
\frac{\partial }{\partial v_{\perp}} + \frac{k_{\parallel} v_{\perp} }{\omega} \frac{\partial }{\partial v_{\parallel}}$.
The dielectric functions R, L, and P are then given by \cite{stix1992waves}
\begin{subequations}
\label{RLP_DR}
\begin{align}
\label{RL_DR}
R, L &= 1 + \sum_{s}\frac{\omega_{ps}^2}{2\omega}
\int \frac{v_{\perp} \hat G F_{s}}{\omega - k_{\parallel} v_{\parallel} - n\omega_{cs}} 
d\bm{v}, 
\\
 \label{P_DR}
P &= 1 + \sum_{s}\frac{\omega_{ps}^2}{\omega}
\int \frac{v_{\parallel} 
\left(\partial F_{s}/\partial v_{\parallel}\right)}{\omega - k_{\parallel} v_{\parallel}} d\bm{v}=0,
\end{align}
\end{subequations}
here,  $n=-1$ and $n=1$ in Eq. (\ref{RL_DR}) correspond to the R- and L-modes, respectively. The dielectric tensor elements in Eqs. (\ref{DielectricTensor_para}) satisfy the symmetry relations $K_{\parallel 11} = (R + L)/2 = K_{\parallel 22}$, $K_{\parallel 12} = -i(R - L)/2 = -K_{\parallel 21}$, and $K_{\parallel 33} = P=0$. 
Substituting the Kappa-modified plasma dispersion functions $Z_{\kappa_s}(\xi_{n})$ from Eq. (\ref{MPDFs}) into Eq. (\ref{RLP_DR}) yields,
\begin{subequations}
\begin{align}
R^{\mathrm{SK}}, L^{\mathrm{SK}} &= 1 + \sum_{s} \frac{\omega_{ps}^2}{\omega^2} A_{s}^{\mathrm{SK}}
+\sum_s \frac{\omega_{ps}^2}{\omega^2}
\left(\xi_0 + A_{s}^{\mathrm{SK}}\xi_{n} \right) Z_{\kappa_s}(\xi_{n}),
\\
P^{\mathrm{SK}} &= 1 - \sum_{s}\frac{\omega_{ps}^2}{k_{\parallel}^2 \theta_{\parallel s}^2}
Z_{\kappa_s}^{\prime}(\xi_{0}) = 0.
\end{align}
\end{subequations}
Using the rational expressions in Eq. (\ref{MPDF_ClosedForms}), the susceptibility components of the dielectric tensor (\ref{DielectricTensor_para}) can be written in compact form: 
\begin{subequations}
\label{chi_SK_parallel_rationalForm}
\begin{align}
\label{chi11_SK_parallel}
&\chi_{\parallel 11}^{\mathrm{SK}} 
= \sum_s \frac{\omega_{ps}^2  A_{s}^{\mathrm{SK}}}{\omega^2}
+ \sum_s \sum_{n=\pm1} \sum_{l=1}^{\kappa_{s}}
\frac{\omega_{ps}^2}{\omega^2}
\left[
\frac{(A_s^{\mathrm{SK}}+1) b_{sl}}{\left(\omega - c_{sn}\right)^{l-1}}
+ \frac{b_{sn} b_{sl}} {\left(\omega - c_{sn}\right)^l}\right],
\\
\label{chi12_SK_parallel}
&\chi_{\parallel 12}^{\mathrm{SK}} 
= i\sum_s \sum_{n=\pm1} \sum_{l=1}^{\kappa_{s}}
\frac{\omega_{ps}^2}{\omega^2} n
\left[\frac{(A_s^{\mathrm{SK}}+1) b_{sl}}{\left(\omega - c_{sn}\right)^{l-1}}
+ \frac{b_{sn} b_{sl}} {\left(\omega - c_{sn}\right)^l} \right],
\\
\label{chi33_SK_parallel}
&\chi_{\parallel 33}^{\mathrm{SK}} = \sum_{s}\sum_{l=1}^{\kappa_s} 
\omega_{p s}^2 \frac{2l b_{sl}}{\left(\omega - c_{s0} \right)^{l+1}}.
\end{align}
\end{subequations}
where the susceptibility elements satisfy the symmetry relations $\chi_{\parallel 11}^{\mathrm{SK}} = \chi_{\parallel 22}^{\mathrm{SK}}$, $\chi_{\parallel 12}^{\mathrm{SK}} = -\chi_{\parallel 21}^{\mathrm{SK}}$. The parameters are defined as $c_{s0} = k_{\parallel} u_{dzs} - i\sqrt{\kappa_s} k_{\parallel} \theta_{\parallel s}$ and $b_{sn} = n\omega_{cs} - i\sqrt{\kappa_s} k_{\parallel} \theta_{\parallel s} (A_{s}^{SK} + 1)$.

Similarly,  the SM susceptibility can be written in compact form using the $J$-pole approximation : 
\begin{subequations}
\label{chi_SM_parallel_rationalForm}
\begin{align}
\label{chi11_SM_parallel__rational}
&\chi_{\parallel 11}^{\mathrm{SM}} 
= \sum_s \frac{\omega_{ps}^2}{\omega^2} A_s^{\mathrm{SM}}
- \sum_{snj} \omega_{ps}^2 \frac{b_{snj}/c_{snj}}{\omega^2 } 
+\sum_{snj} \omega_{ps}^2 \frac{b_{sj} + b_{snj}/c_{snj}}{\omega (\omega - c_{snj})},
\\
\label{chi12_SM_parallel_rational}
&\chi_{\parallel 12}^{\mathrm{SM}} = 
-i\sum_{snj} \omega_{ps}^2 \frac{n b_{snj}/c_{snj}}{\omega^2}
+ i\sum_{snj} \omega_{ps}^2 n\frac{b_{sj} + b_{snj}/c_{snj}}{\omega (\omega - c_{snj})},
\\
\label{chi33_SM_parallel_rational}
&\chi_{\parallel 33}^{\mathrm{SM}} 
= 2\sum_{sj}\frac{\omega_{ps}^2}{k_{\parallel} \theta_{\parallel s}}
\frac{b_j  c_j}{\omega - c_{s0j}},
\end{align}
\end{subequations}
where $b_{sj} = (1+A_s^{\mathrm{SM}}) b_{j}/2$,
$b_{snj} = -\left[(1+A_s^{\mathrm{SM}}) k_{\parallel} u_{dzs} 
+ n\omega_{cs} A_s^{\mathrm{SM}}\right]b_{j}/2$,
$c_{snj} = n\omega_{cs} + k_{\parallel} u_{dzs} + c_j k_{\parallel} \theta_{\parallel s}$, and $c_{s0j} = k_{\parallel} u_{dzs} + c_j k_{\parallel} \theta_{\parallel s}$.

\subsubsection{Dielectric tensor for perpendicular propagation}
For perpendicular propagation ($k_{\parallel}=0$), the dielectric tensor elements are given by
\begin{subequations}
\label{DielectricTensor_perp}
\begin{align}
& \left[
\begin{array}{c}
K_{\perp 11}-1 \\
K_{\perp 12} \\
K_{\perp 22}-1
\end{array}
\right]
= 
\sum_{s} \frac{\omega^2_{ps}}{\omega^2} \int v_{\perp} d\bm{v}
\sum_{n=-\infty}^{\infty}
\left(\frac{\omega}{\omega - n\omega_{cs}}\right)
\left[
\begin{array}{c}
\frac{n^2}{\mu_s^2} J_{n}^2  
\\
i\frac{n}{\mu_s}  J_n  J_n^{\prime}  
\\
J_n^{\prime 2} 
\end{array}
\right]
\frac{\partial F_{s}}{\partial v_{\perp}},
\\
&
K_{\perp 33}-1
= \sum_{s} \frac{\omega^2_{ps}}{\omega} \int v_{\perp} d\bm{v}
\sum_{n=-\infty}^{\infty}
J_n^{2} \frac{v_{\parallel}}{v_{\perp}} 
\frac{\left[
\left(\frac{n \omega_{cs}}{\omega} \frac{v_{\parallel}}{v_{\perp}} \right)
\frac{\partial}{\partial v_{\perp}} 
+ \left(1- \frac{n \omega_{cs}}{\omega}\right) \frac{\partial }{\partial v_{\parallel}}
\right] F_{s}}
{\omega - n\omega_{cs}}.
\end{align}
\end{subequations}
The SK susceptibility components take the following rational forms:
\begin{subequations}
\label{chi_SK_perp}
\begin{align}
\label{chi11_SK}
\chi_{\perp 11} &= \sum_{sn} \frac{\omega_{ps}^2}{\omega^2}
\left[\frac{1-\Delta_s(1+\beta_s)}{\beta_s}\right]
\frac{n^2}{\lambda_s^2}
\frac{\omega}{(\omega - n\omega_{cs})} S_3,
\\
\label{chi12_SK}
\chi_{\perp 12} &= \sum_{sn} \frac{\omega_{ps}^2}{\omega^2}
\left[\frac{1-\Delta_s(1+\beta_s)}{\beta_s}\right]
\frac{in}{\lambda_s^2} \frac{\omega}{(\omega - n\omega_{cs})} S_5,
\\
\label{chi22_SK}
\chi_{\perp 22} &= \sum_{sn} \frac{\omega_{ps}^2}{\omega^2}
\left[\frac{1-\Delta_s (1+\beta_s)}{\beta_s}\right]
\frac{1}{\lambda_s^2} \frac{\omega}{(\omega - n\omega_{cs})} S_6,
\\
\label{chi33_SK_perp}
\begin{split}
\chi_{\perp 33} &= -\sum_{s} \frac{\omega^2_{ps}}{\omega^2}
\left[\frac{\theta_{\perp s}^2 - \Delta_s \theta_{\parallel s}^2 - \Delta_s(2-1/\kappa_s)u_{dzs}^2}{\theta_{\perp s}^2} \right]
\\
&\quad -\sum_{sn} \frac{\omega^2_{ps}}{\omega^2} 
\left(\frac{1-\beta_s \Delta_s}{1-\beta_s}\right) 
\frac{\theta_{\parallel s}^2}{\lambda_s \theta_{\perp s}^2}
\left(\frac{\omega}{\omega - n\omega_{cs}} \right)
\left(S_1 + \frac{2u_{dzs}^2}{\theta_{\parallel s}^2} S_3\right)
\\
&\quad +\sum_{sn} \frac{\omega^2_{ps}}{\omega^2} 
\left[\frac{1-\Delta_s}{\beta_s(1-\beta_s)}\right]
\frac{\theta_{\parallel s}^2}{\lambda_s \theta_{\perp s}^2}
\left(\frac{\omega}{\omega - n\omega_{cs}}\right)
\left(S_2+ \frac{2u_{dzs}^2}{\theta_{\parallel s}^2} S_4\right),
\end{split}
\end{align}
\end{subequations}
where $\mu_s = k_{\perp} v_{\perp}/\omega_{cs}$, and $\lambda_{s} = k_{\perp}^2 \theta_{\perp s}^2/(2\omega_{cs}^2)$. The susceptibility components satisfy the symmetry relations $\chi_{\perp 13} = \chi_{\perp 31}$, $\chi_{\perp 21} = -\chi_{\perp 12}$, and $\chi_{\perp 23} = -\chi_{\perp 32}$. The six integrals $S_1$--$S_6$, in Eq. (\ref{chi_SK_perp}) are expressed in terms of the following integral:
\begin{equation}
\label{S_kappa_perp}
S_{\kappa_s}\left(p_1,p_2,p_3,p_4,\beta_s\right) 
= \frac{\left(\kappa_s^2-1/4\right)}{\kappa_s^2}
\int_{0}^{\infty} \frac{J_{n}^{p_1}(\mu_s) J_{n}^{\prime p_2}(\mu_s) \mu_s^{p_3}}{\left(1 + \frac{\mu_s^2}{2\beta_s\lambda_s \kappa_{s}}\right)^{\kappa_{s}+p_4}} d\mu_s,
\end{equation}
where $J_n$ and $J_n^\prime$ denote the Bessel function of the first kind of order $n$ and its derivative, respectively. The integrals $S_1$--$S_6$ are defined as follows:
\begin{eqnarray}
\begin{cases}
S_1= \left(\frac{\kappa_s}{\kappa_s+1/2}\right)
S_{\kappa_s} (2,0,1,1/2,1),
\quad
S_2 = \left(\frac{\kappa_s}{\kappa_s+1/2}\right) 
S_{\kappa_s} (2,0,1,1/2,\beta_s),
\\
S_3= S_{\kappa_s} (2,0,1,3/2,1),
\quad
S_5= S_{\kappa_s} (1,1,2,3/2,1),
\quad
S_6= S_{\kappa_s} (0,2,3,3/2,1).
\end{cases}
\end{eqnarray}
To ensure numerical stability in the limit $\lambda_s \to 0$ (corresponding to $k_{\perp} \to 0$ or $\theta_{\perp s} \to 0$), we introduce the change of variables $\hat{\mu}_s = \mu_s/\sqrt{2\lambda_s}$, following Ref. \cite{Summers1994}. The resulting integral is
\begin{equation}
\label{S_kappa_perp1}
S_{\kappa_s}\left(p_1,p_2,p_3,p_4,\beta_s\right) 
= \left(\sqrt{2\lambda_s}\right)^{p_3+1}
\frac{\left(\kappa_s^2-1/4\right)}{\kappa_s^2}
\int_{0}^{\infty} \frac{J_{n}^{p_1}(\sqrt{2\lambda_s}\hat\mu_s) 
J_{n}^{\prime p_2}(\sqrt{2\lambda_s}\hat\mu_s) 
\hat\mu_s^{p_3}}{\left(1 + \frac{\hat\mu_s^2}{\beta_s \kappa_{s}}\right)^{\kappa_{s}+p_4}} d\hat\mu_s.
\end{equation}

\section{The BO-SK Matrix Eigenvalue Method}
\label{sec3:level1}
Kinetic wave-particle interactions are described by the linearized Vlasov-Maxwell system. The resulting dispersion relation is generally transcendental and is commonly solved using iterative root-finding methods, which may fail to identify some solutions depending on the initial guesses. Here, we formulate the problem as a linear eigenvalue problem by combining the dielectric response obtained from the linearized Vlasov equation with Maxwell's equations. By approximating the dielectric tensor with rational functions, the kinetic wave spectrum can be determined without iterative root finding. The linearized Maxwell equations are:
\begin{subequations}
\begin{align}
\label{Maxwell_Eq1}
\nabla \times \delta \bm{E} &= 
-\frac{\partial \delta \bm{B}}{\partial t},
\\
\label{Maxwell_Eq2}
\nabla \times \delta \bm{B} &=
\mu_0 \delta \bm{J} 
+ \mu_0 \epsilon_0 \frac{\partial\delta \bm{E}}{\partial t} 
= \mu_0 \epsilon_0 \bm{\mathcal\epsilon} \cdot 
\frac{\partial \delta \bm{E}}{\partial t}.
\end{align}
\end{subequations}
Applying the Fourier-Laplace transform ($\nabla \to i\bm{k}$ and $\partial/\partial t \to -i\omega$) to Eqs. (\ref{Maxwell_Eq1}) and (\ref{Maxwell_Eq2}) yields the wave equation $\det\left(\bm{k}\bm{k} 
-k^2\mathbf{I} + \frac{\omega^2}{c^2}\bm{\mathcal\epsilon}\right) = 0$, where the dielectric tensor is related to the susceptibility tensor by $\bm{\mathcal{\epsilon}}=\mathbf{I}+\bm{\mathcal{\chi}}$. The perturbed current is given by $\delta \bm{J}= -i\epsilon_0 \omega\bm{\mathcal\chi}\cdot \delta \bm{E}$. 
The construction of the linear eigenvalue problem is described in the following subsections.

\subsection{Matrix Formulation for Parallel Propagation}
For parallel propagation, the perturbed current components are
\begin{equation}
\label{OhmsLaw_matrix_parallel}
\begin{pmatrix}
\delta J_{\parallel x} \\ \delta J_{\parallel y} \\ \delta J_{\parallel z} 
\end{pmatrix}
= 
-i\epsilon_0 \omega 
\begin{pmatrix}
\chi_{\parallel 11} & \chi_{\parallel 12} & 0
\\
\chi_{\parallel 21} & \chi_{\parallel 22} & 0 
\\
0  & 0 & \chi_{\parallel 33}
\end{pmatrix} 
\begin{pmatrix}
\delta E_{x} \\ \delta E_{y} \\ \delta E_{z}
\end{pmatrix}.
\end{equation}
The total susceptibility tensor is the sum of the contributions from the SK and SM species:
$\chi_{\parallel ij} = \sum_{s=1}^{S_{\mathrm{SK}}} \chi_{\parallel s,ij}^{\mathrm{SK}} + \sum_{s=1}^{S_{\mathrm{SM}}} \chi_{\parallel s,ij}^{\mathrm{SM}}$, where $S_{\mathrm{SK}}$ and $S_{\mathrm{SM}}$ denote the number of SK and SM species, respectively, and $S = S_{\mathrm{SK}} + S_{\mathrm{SM}}$ is the total number of species.
Substituting the SK susceptibility components from Eq. (\ref{chi_SK_parallel_rationalForm}) into Eq. (\ref{OhmsLaw_matrix_parallel}) yields
\begin{subequations}
\begin{align}
\begin{split}
\label{Jx_SK}
\delta J_{\parallel x}^\mathrm{SK} 
&= \frac{b_{x10} \delta E_{x} 
+ \sum_{sn} 
\left(b_{x11s1}\delta E_{x} + b_{x21sn1}\delta E_{y} \right)
}{\omega}
\\
& \quad
+\sum_{sn}\sum_{l=2}^{\kappa_s} 
\frac{b_{x11sl}  \delta E_{x} + b_{x21snl} \delta E_{y}}
{\omega\left(\omega - c_{sn}\right)^{l-1}}
+ \sum_{sn} \sum_{l=1}^{\kappa_s} 
\frac{b_{x12snl}\delta E_{x} + b_{x22snl}\delta E_{y}}
 {\omega \left(\omega - c_{sn}\right)^l},
\end{split}
\\
\begin{split}
\label{Jy_SK}
\delta J_{\parallel y}^\mathrm{SK}
&= \frac{b_{y20}\delta E_{y} + \sum_{sn}
\left(b_{y11snl1}\delta E_{x} + b_{y21s1}\delta E_{y}\right)}{\omega} 
\\
&\quad
+ \sum_{sn} \sum_{l=2}^{\kappa_s} 
\frac{b_{y11snl} \delta E_{x} + b_{y21sl} \delta E_{y}}{\omega \left(\omega - c_{sn}\right)^{l-1}} 
+ \sum_{sn} \sum_{l=1}^{\kappa_s} 
\frac{b_{y12snl}\delta E_{x} + b_{y22snl}\delta E_{y}} {\omega \left(\omega - c_{sn}\right)^l},
\end{split}
\\
\begin{split}
\label{Jz_SK}
\delta J_{\parallel z}^\mathrm{SK}
&= \sum_{s} \frac{b_{zs1}\delta E_{z}}{\omega}
+\sum_{s}\sum_{l=2}^{\kappa_s} 
\frac{b_{zsl}  \delta E_{z}}{\omega\left(\omega - c_{s0} \right)^{l-1}}
+\sum_{s}\sum_{l=1}^{\kappa_s}
\left[
\frac{2 c_{s0} b_{zsl} \delta E_{z}}{\omega\left(\omega - c_{s0} \right)^{l}} 
+ \frac{c_{s0}^2 b_{zsl}\delta E_{z}}{\omega\left(\omega - c_{s0} \right)^{l+1}}
\right],
\end{split}
\end{align}
\end{subequations}
where
\begin{eqnarray}
\begin{split}
&b_{x10} = -i\epsilon_0 \sum_s \omega_{ps}^2 A_{s}^\mathrm{SK},
\quad
b_{x11sl} = -i\epsilon_0 \omega_{ps}^2 (A_{s}^\mathrm{SK}+1) b_{sl},
\quad
b_{x12snl} = -i\epsilon_0 \omega_{ps}^2 b_{sn} b_{sl},
\\
&b_{x21snl} = \epsilon_0 \omega_{ps}^2 n(A_{s}^\mathrm{SK}+1) b_{sl},
\quad
b_{x22snl} = \epsilon_0 \omega_{ps}^2 n b_{sn} b_{sl}.
\quad
b_{y11snl} = - \epsilon_0 \omega_{ps}^2 n(A_{s}^\mathrm{SK}+1) b_{sl},
\\
&b_{y12snl} = -\epsilon_0 \omega_{ps}^2 n b_{sn} b_{sl},
\quad
b_{y20} = -i\epsilon_0 \sum_s \omega_{ps}^2 A_{s}^\mathrm{SK},
\quad
b_{y21sl} = -i\epsilon_0 \omega_{ps}^2 (A_{s}^\mathrm{SK}+1) b_{sl},
\\
&b_{y22snl} = -i\epsilon_0 \omega_{ps}^2 b_{sn} b_{sl}.
\end{split}
\end{eqnarray}
Equations (\ref{Jx_SK}), (\ref{Jy_SK}), and (\ref{Jz_SK}) can be written as the following linear system:
\begin{subequations}
\begin{align}
\label{xsnlj_matrix_SK}
&\begin{cases}
\begin{split}
&\omega \delta J_{\parallel x}^\mathrm{SK}
= b_{x10} \delta E_{x} + \sum_{sn} b_{x11s1} \delta E_{x} 
+ \sum_{sn} b_{x21sn1} \delta E_{ y} 
+ \sum_{sn}\sum_{l=1}^{\kappa_s} x_{snl1},
\\
&\omega x_{snl1} = c_{sn} x_{snl1} + x_{snl2}, \quad \text{(if $l >2$)}
\\
&\qquad \quad \vdots\\
&\omega x_{snl,l-1} = b_{x11sl}\delta E_{x} + b_{x21snl}\delta E_{y} 
+ c_{sn} x_{snl,l-1} + x_{snll}, \quad 
\text{(if $l >1$)}
\\
&\omega x_{snll} = 
b_{x12snl}\delta E_{x} + b_{x22snl}\delta E_{y} + c_{sn} x_{snll}, 
\end{split}
\end{cases}
\\
&\begin{cases}
\label{ysnlj_matrix_SK}
\begin{split}
&\omega \delta J_{\parallel y}^\mathrm{SK}
= b_{y20} \delta E_{y} 
+ \sum_{sn} b_{y11sn1} \delta E_{x} 
+ \sum_{sn} b_{y21s1} \delta E_{y}
+ \sum_{sn}\sum_{l=1}^{\kappa_s} y_{snl1},
\\
&\omega y_{snl1} = c_{sn} y_{snl1} + y_{snl2}, \quad \text{(if $l >2$)}
\\
&\qquad \quad \vdots\\
&\omega y_{snl,l-1} = b_{y11snl}\delta E_{x} 
+ b_{y21sl}\delta E_{y} 
+ c_{sn} y_{snl,l-1} + y_{snll}, \quad \text{(if $l >1$)}
\\
&\omega y_{snll} = b_{y12snl}\delta E_{x} 
+ b_{y22snl}\delta E_{y} + c_{sn} y_{snll}, 
\end{split}
\end{cases}
\\
&\begin{cases}
\label{zsnlj_matrix_SK}
\begin{split}
&\omega \delta J_{\parallel z}^\mathrm{SK} 
= \sum_{s} b_{zs1} \delta E_{z} + \sum_{s}\sum_{l=1}^{\kappa_s} z_{sl1}, 
\\
&\omega z_{sl1} = c_{s0} z_{sl1} + z_{sl2}, \quad \text{(if $l >2$)}
\\
&\qquad \quad \vdots
\\
&\omega z_{sl,l-1} = b_{zsl}\delta E_{z} 
+ c_{s0} z_{sl,l-1} +  z_{sll},  \quad \text{(if $l >1$)}
\\
&\omega z_{sll} = 2c_{s0} b_{zsl}\delta E_{z} + c_{s0} z_{sll} +  z_{sl,l+1}, 
\\
&\omega z_{sl,l+1} = c_{s0}^2 b_{zsl}\delta E_{z} + c_{s0} z_{sl,l+1}.
\end{split}
\end{cases}
\end{align}
\end{subequations}
The dimensions of the $x$ and $y$ components are $N_{\parallel x}^\mathrm{SK} = N_{\parallel y}^\mathrm{SK} = 1+ \sum_{s=1}^{S_{\mathrm{SK}}}\sum_{n=-1,1}\sum_{l=1}^{\kappa_s} l = 1 + \sum_{s=1}^{S_{\mathrm{SK}}}(1+\kappa_s)\kappa_s$, while the dimension of the $z$-component is $N_{\parallel z}^\mathrm{SK} = 1+ \sum_{s=1}^{S_{\mathrm{SK}}}\sum_{l=1}^{\kappa_s}(l+1) = 1+\sum_{s=1}^{S_{\mathrm{SK}}}\frac{(3+\kappa_s)\kappa_s}{2}$. The total dimension of the SK linear system is $N_{\parallel}^\mathrm{SK} = 2 N_{\parallel x}^\mathrm{SK} + N_{\parallel z}^\mathrm{SK}$.

For the SM species, substituting the susceptibility components from Eq. (\ref{chi_SM_parallel_rationalForm}) into Eq. (\ref{OhmsLaw_matrix_parallel}) gives
\begin{equation}
\label{Jxyz_SM}
\begin{pmatrix}  
\delta J_{\parallel x}^\mathrm{SM} \\
\delta J_{\parallel y}^\mathrm{SM}  \\
\delta J_{\parallel z}^\mathrm{SM} 
\end{pmatrix}
=
\begin{pmatrix} 
\frac{b_{x1}^\mathrm{SM} }{\omega} 
+ \sum_{snj} \frac{b_{x1snj}^\mathrm{SM}}{\omega - c_{snj}} 
& \frac{b_{x2}^\mathrm{SM}}{\omega} 
+ \sum_{snj} \frac{b_{x2snj}^\mathrm{SM}}{\omega - c_{snj}}
& 0
\\
\frac{b_{y1}^\mathrm{SM}}{\omega} 
+ \sum_{snj}\frac{b_{y1snj}^\mathrm{SM}}{\omega - c_{snj}}  
& \frac{b_{y2}^\mathrm{SM}}{\omega} 
+ \sum_{snj} \frac{b_{y2snj}^\mathrm{SM}}{\omega-c_{snj}}
& 0
\\
0 & 0
& \sum_{sj} \frac{b_{zsj}^\mathrm{SM}}{\omega - c_{s0j}} 
\end{pmatrix}
\begin{pmatrix}  
\delta E_{x}  \\
\delta E_{y}  \\
\delta E_{z}
\end{pmatrix},
\end{equation}
where
\begin{eqnarray}
\begin{split}
&b_{x1}^\mathrm{SM} 
= i\epsilon_0 \left(-\sum_s \omega_{ps}^2 A_s^{\mathrm{SM}}
+ \sum_{snj}\omega_{ps}^2 b_{snj}/c_{snj} \right),
\quad
b_{x2}^\mathrm{SM} = -\epsilon_0 \sum_{snj} \omega_{ps}^2 n b_{snj}/c_{snj},
\\
&b_{y1}^\mathrm{SM} 
= \epsilon_0 \sum_{snj}\omega_{ps}^2 n b_{snj}/c_{snj},
\quad
b_{y2}^\mathrm{SM} 
= i\epsilon_0 \left(-\sum_s \omega_{ps}^2 A_s^{\mathrm{SM}}
+ \sum_{snj}\omega_{ps}^2 b_{snj}/c_{snj} \right),
\\
&b_{x1snj}^\mathrm{SM} 
= -i\epsilon_0 \omega_{ps}^2 \left(b_{sj} + b_{snj}/c_{snj}\right),
\quad
b_{x2snj}^\mathrm{SM} 
= \epsilon_0 \omega_{ps}^2 n \left(b_{sj} + b_{snj}/c_{snj}\right),
\\
&b_{y1snj}^\mathrm{SM} 
= -\epsilon_0 \omega_{ps}^2 n \left(b_{sj} + b_{snj}/c_{snj}\right),
\quad
b_{y2snj}^\mathrm{SM} 
= -i\epsilon_0 \omega_{ps}^2 \left(b_{sj} + b_{snj}/c_{snj}\right),
\\
&b_{zsj}^\mathrm{SM} 
= -2i \epsilon_0 \omega_{ps}^2 \frac{b_j c_j c_{s0j}}{k_{\parallel} \theta_{\parallel s}}. 
\end{split}
\end{eqnarray}
The perturbed current components in Eq. (\ref{Jxyz_SM}) can be written as the following linear system:
\begin{subequations}
\label{xyz_snj}
\begin{align}
\label{xsnj_SM}
&\begin{cases}
\begin{split}
\omega \delta J_{\parallel x1}^\mathrm{SM} 
&= b_{x1}^\mathrm{SM} \delta E_{x} 
+ b_{x2}^\mathrm{SM} \delta E_{y},
\\
\omega \delta J_{\parallel x2}^\mathrm{SM}  
&= \omega \sum_{snj} \tilde{x}_{snj} 
=  \sum_{snj} c_{snj} \tilde{x}_{snj} + \sum_{snj} b_{x1snj}^\mathrm{SM}
\delta E_{x} 
+ \sum_{snj} b_{x2snj}^\mathrm{SM}\delta E_{y},
\\
\omega \tilde{x}_{snj}  &= c_{snj} \tilde{x}_{snj}
+b_{x1snj}^\mathrm{SM}\delta E_{x} 
+ b_{x2snj}^\mathrm{SM} \delta E_{y}, 
\end{split}
\end{cases}
\\
\label{ysnj_SM}
&\begin{cases}
\begin{split}
\omega \delta J_{\parallel y1}^\mathrm{SM} 
&= b_{y1}^\mathrm{SM} \delta E_{x} 
+ b_{y2}^\mathrm{SM} \delta E_{y},
\\
\omega \delta J_{\parallel y2}^\mathrm{SM}  
&= \omega \sum_{snj} \tilde{y}_{snj} 
=  \sum_{snj} c_{snj} \tilde{y}_{snj} 
+ \sum_{snj} b_{y1snj}^\mathrm{SM}\delta E_{x} 
+ \sum_{snj} b_{y2snj}^\mathrm{SM}\delta E_{y},
\\
\omega \tilde{y}_{snj}  &= c_{snj} \tilde{y}_{snj}
+ b_{y1snj}^\mathrm{SM}\delta E_{x} 
+ b_{y2snj}^\mathrm{SM} \delta E_{y}.
\end{split}
\end{cases}
\\
\label{zsnj_SM}
&\begin{cases}
\begin{split}
\omega \delta J_{\parallel z}^\mathrm{SM}  
&= \omega \sum_{sj} \tilde{z}_{sj} 
=  \sum_{sj} c_{s0j} \tilde{z}_{sj} + \sum_{sj} b_{zsj}^\mathrm{SM}
\delta E_{z},
\\
\omega \tilde{z}_{sj}  &= c_{s0j} \tilde{z}_{sj} + b_{zsj}^\mathrm{SM}
\delta E_{z}.
\end{split}
\end{cases}
\end{align}
\end{subequations}
The summation operators in Eqs. (\ref{xsnj_SM}) and (\ref{ysnj_SM}), and in Eqs. (\ref{zsnj_SM}) are defined as
$\sum_{snj} = \sum_{s=1}^{S_\mathrm{SM}}\sum_{n=\pm1}\sum_{j=1}^J$, $\sum_{sj} = \sum_{s=1}^{S_\mathrm{SM}}\sum_{j=1}^J$. 
The $x$ and $y$ components of the SM perturbed current are $\delta J_{\parallel x}^\mathrm{SM} =  \delta J_{\parallel x1}^\mathrm{SM} + \delta J_{\parallel x2}^\mathrm{SM}$ and $\delta J_{\parallel y}^\mathrm{SM} = \delta J_{\parallel y1}^\mathrm{SM} + \delta J_{\parallel y2}^\mathrm{SM}$. 
The dimensions of the linear systems in Eqs. (\ref{xsnj_SM})--(\ref{zsnj_SM}) are $N_{\parallel x}^\mathrm{SM} = N_{\parallel y}^\mathrm{SM}= 2+2 S_\mathrm{SM}\times J$, $N_{\parallel z}^\mathrm{SM} = 1 + S_\mathrm{SM}\times J$. The total dimension of the SM linear system is therefore $N_{\parallel}^\mathrm{SM} = 2N_{\parallel x}^\mathrm{SM} + N_{\parallel z}^\mathrm{SM}$.

\subsection{Matrix Formulation for Perpendicular Propagation}
For perpendicular propagation, the perturbed current is given by
\begin{equation}
\label{OhmsLaw_matrix}
\begin{pmatrix}
\delta J_{\perp x} \\ \delta J_{\perp y} \\ \delta J_{\perp z} 
\end{pmatrix}
= 
-i\epsilon_0 \omega 
\begin{pmatrix}
\chi_{\perp 11} & \chi_{\perp 12} & 0 \\
\chi_{\perp 21} & \chi_{\perp 22} & 0 \\
0 & 0 & \chi_{\perp 33}
\end{pmatrix} 
\begin{pmatrix}
\delta E_{x} \\ \delta E_{y} \\ \delta E_{z}
\end{pmatrix}.
\end{equation}
Substituting the SK susceptibility components from Eq. (\ref{chi_SK_perp}) into Eq. (\ref{OhmsLaw_matrix}) gives
\begin{equation}
\label{linearSystem_SK_perp}
\begin{pmatrix}  
\delta J_{\perp x} \\
 \delta J_{\perp y} \\
 \delta J_{\perp z}
\end{pmatrix}
=
\begin{pmatrix}
\sum_{sn} \frac{b_{x1sn}}{\omega-n\omega_{cs}} & 
\sum_{sn} \frac{b_{x2sn}}{\omega-n\omega_{cs}} &
0
\\
\sum_{sn}\frac{b_{y1sn}}{\omega-n\omega_{cs}}  & 
\sum_{sn} \frac{b_{y2sn}}{\omega-n\omega_{cs}} &
0
\\
0  & 
0  &
 \frac{b_{z3}}{\omega} + \sum_{sn} \frac{b_{z3sn}}{\omega-n\omega_{cs}} 
\end{pmatrix}
\begin{pmatrix}  
\delta E_{x} \\
\delta E_{y} \\
\delta E_{z}
\end{pmatrix}.
\end{equation}
The coefficients are defined as
\begin{eqnarray}
\begin{split}
&b_{x1sn} = -i\epsilon_0 \omega_{ps}^2 
\left[\frac{1-\Delta_s(1+\beta_s)}{\beta_s}\right] \frac{n^2}{\lambda_s^2} S_3,
\quad
b_{x2sn} = \epsilon_0 \omega_{ps}^2 
\left[\frac{1-\Delta_s(1+\beta_s)}{\beta_s}\right] 
\frac{n}{\lambda_s^2}S_5,
\\
&b_{y1sn} = -\epsilon_0 \omega_{ps}^2 
\left[\frac{1-\Delta_s(1+\beta_s)}{\beta_s}\right] 
\frac{n}{\lambda_s^2} S_5,
\quad
b_{y2sn} = -i\epsilon_0 \omega_{ps}^2 
\left[\frac{1-\Delta_s(1+\beta_s)}{\beta_s}\right] 
\frac{1}{\lambda_s^2}S_6,
\\
&b_{z3sn} = i\epsilon_0 \omega_{ps}^2 
\frac{1}{\lambda_s} \frac{\theta_{\parallel s}^2}{\theta_{\perp s}^2} 
\left\{\left(\frac{1-\beta_s \Delta_s}{1-\beta_s}\right) 
\left(S_1 + \frac{2u_{dzs}^2}{\theta_{\parallel s}^2} S_3\right)
-\left[\frac{1-\Delta_s}{\beta_s(1-\beta_s)}\right]
\left(S_2+ \frac{2u_{dzs}^2}{\theta_{\parallel s}^2} S_4\right)\right\},
\\
&b_{z3} = i\epsilon_0 \sum_{sn}\omega_{ps}^2
\left[\frac{\theta_{\perp s}^2 - \Delta_s \theta_{\parallel s}^2 - \Delta_s(2-1/\kappa_s)u_{dzs}^2}{\theta_{\perp s}^2} \right].
\end{split}
\end{eqnarray}
The perturbed current in Eq. (\ref{linearSystem_SK_perp}) can be written as three separate linear subsystems for the $x$, $y$, and $z$ components:
\begin{subequations}
\begin{align}
\label{M_Jx_SK}
&\begin{cases}
\omega \delta {J}_{\perp x} = \omega \sum_{sn} x_{sn}
= \sum_{sn} (n\omega_{cs} x_{sn} + b_{x1sn} \delta E_{x} 
+ b_{x2sn} \delta E_{y}),
\\ 
\omega x_{sn} = n\omega_{cs} x_{sn} + b_{x1sn} \delta E_{x} 
+ b_{x2sn} \delta E_{y},
\end{cases}
\\
\label{M_Jy_SK}
&\begin{cases}
\omega \delta {J}_{\perp y} = \omega \sum_{sn} y_{sn}
= \sum_{sn} (n\omega_{cs} y_{sn} + b_{y1sn} \delta E_{x} + b_{y2sn} \delta E_{y}),
\\ 
\omega y_{sn} = n\omega_{cs} y_{sn} + b_{y1sn} \delta E_{x} + b_{y2sn} \delta E_{y},
\end{cases}
\\
\label{M_Jz_SK}
&\begin{cases}
\omega \delta J_{\perp z} = b_{z3} \delta E_{z} + \omega \sum_{sn} z_{sn}
= b_{z3} \delta E_{z} + \sum_{sn} 
(n\omega_{cs} z_{sn} + b_{z3sn}\delta E_{z}),
\\ 
\omega z_{sn} 
= n\omega_{cs} z_{sn} + b_{z3sn} \delta E_{z}.
\end{cases}
\end{align}
\end{subequations}
Coupling these subsystems in Eqs. (\ref{M_Jx_SK})--(\ref{M_Jz_SK}) with Maxwell's equations gives a closed linear system. The total dimension is $N_{\mathrm{\perp}}^\mathrm{SK} = 3N_{\perp x}^\mathrm{SK} +6$, where $N_{\perp x}^\mathrm{SK} = 1+\sum_{s=1}^{S_{\mathrm{SK}}}(2N_s+1)$.

\subsection{Unified formulation for the BO-SK solver}
\label{Unified formulation for the BO-SK solver}
For parallel propagation, the unified SK-SM linear system consists of the SK current-response system (Eqs. (\ref{xsnlj_matrix_SK})--(\ref{zsnlj_matrix_SK})), the SM current-response system (Eqs. (\ref{xsnj_SM})--(\ref{zsnj_SM})), and the component-wise linearized Maxwell equations:
\begin{subequations}
\label{Maxwell_eqs}
\begin{align}
\label{eq: Maxwell_Ex}
\omega \delta E_x &= c^2 k_z \delta B_y - i \frac{\delta J_x}{\epsilon_0}, 
\\
\label{eq: Maxwell_Ey}
\omega \delta E_y &= -c^2 k_z \delta B_x + c^2 k_x \delta B_z - i \frac{\delta J_y}{\epsilon_0}, 
\\
\label{eq: Maxwell_Ez}
\omega \delta E_z &= -c^2 k_x \delta B_y - i \frac{\delta J_z}{\epsilon_0},
\\
\label{eq: Maxwell_Bx}
\omega \delta B_x &= -k_z \delta E_y,
\\
\label{eq: Maxwell_By}
\omega \delta B_y &= k_z \delta E_x - k_x \delta E_z,
\\
\label{eq: Maxwell_Bz}
\omega \delta B_z &= k_x \delta E_y.
\end{align}
\end{subequations}
In Eqs. (\ref{eq: Maxwell_Ex})--(\ref{eq: Maxwell_Ez}), the perturbed current includes contributions from both SK and SM species: $\delta J_{\parallel i} = \delta J_{\parallel i}^\mathrm{SK} + \delta J_{\parallel i}^\mathrm{SM}$ (for $i=x,y,z$). For parallel propagation ($k_{x}=0$, $k_{z}\neq 0$), the system is written as the linear eigenvalue problem $\omega \bm{x} = \mathbf{M} \bm{x}$, where the state vector and system matrix are $\bm{x} = \left[\bm{x}_{\parallel}^\mathrm{SK}, \bm{x}_{\parallel}^\mathrm{SM}, \delta \bm{J}_{\parallel 1}^\mathrm{SM}, \delta \bm{E}, \delta \bm{B} \right]^T$, $\mathbf{M} = \left[\mathbf{M}_{\parallel}^\mathrm{SK},\mathbf{M}_{\parallel}^\mathrm{SM},\mathbf{M}_\mathrm{Maxw}\right]^T$. The subvectors are defined as
\begin{subequations}
\begin{align}
& \bm{x}_{\parallel}^\mathrm{SK} = \left[
\underbrace{x_{snl1},\cdots, x_{snl,l+1}, \delta J_{\parallel x}^\mathrm{SK}}_{N_{\parallel x}^\mathrm{SK}},
\cdots, 
\underbrace{z_{snl1},\cdots, z_{snl,l+1}, \delta J_{\parallel z}^\mathrm{SK}}_{N_{\parallel z}^\mathrm{SK}}
\right],
\\ 
& \bm{x}_{\parallel}^\mathrm{SM} = \left[
\underbrace{\tilde{x}_{snj}, \delta J_{\parallel x2}^\mathrm{SM}}_{N_{\parallel x}^\mathrm{SM}},
\underbrace{\tilde{y}_{snj}, \delta J_{\parallel y2}^\mathrm{SM}}_{N_{\parallel y}^\mathrm{SM}},
\underbrace{\tilde{z}_{sj}, \delta J_{\parallel z}^\mathrm{SM}}_{N_{\parallel z}^\mathrm{SM}}
\right],
\\
&\delta \bm{J}_{\parallel 1}^\mathrm{SM} 
= \left[\delta J_{\parallel x1}^\mathrm{SM}, \delta J_{\parallel y1}^\mathrm{SM} \right],
\quad
\delta \bm{E} = \left[\delta E_x, \delta E_y, \delta E_z \right],
\quad
\delta \bm{B} = \left[\delta B_x, \delta B_y, \delta B_z \right]. 
\end{align}
\end{subequations}
The matrix $\mathbf{M}$ is sparse and has dimension $N_{\parallel\text{cl}} = N_{\parallel}^\mathrm{SK} + N_{\parallel}^\mathrm{SM} + 6$. It consists of three blocks: the SK block $\mathbf{M}_{\parallel}^\mathrm{SK}$ ($N_{\parallel}^{\mathrm{SK}} \times N_{\parallel\text{cl}}$), the SM block $\mathbf{M}_{\parallel}^\mathrm{SM}$ ($N_{\parallel}^\mathrm{SM} \times N_{\parallel\text{cl}}$), and the Maxwell block $\mathbf{M}_{\mathrm{Maxw}}$ ($6 \times N_{\parallel\text{cl}}$). 
The SK and SM blocks are defined by Eqs. (\ref{xsnlj_matrix_SK})--(\ref{zsnlj_matrix_SK}) and Eqs. (\ref{xsnj_SM})--(\ref{zsnj_SM}), respectively. The Maxwell block follows from the linearized Maxwell equations (\ref{Maxwell_eqs}). For SK-only and SM-only systems, the matrix dimensions are $N_{\parallel\text{cl}}^\mathrm{SK} = N_{\parallel}^\mathrm{SK} + 6$, $N_{\parallel\text{cl}}^\mathrm{SM} = N_{\parallel}^\mathrm{SM} + 6$. As $\kappa_{s}\to \infty$, the SK distribution approaches the SM distribution.  For large $\kappa_{s}$, however, the increasing matrix dimension can make the computation prohibitively expensive. The solver therefore switches to the SM representation when $\kappa_{s}$ exceeds a prescribed threshold $\kappa_{\mathrm{th},s}$.

For perpendicular propagation ($k_{x}\neq0$, $k_{z}=0$) , the SK current Eqs. (\ref{M_Jx_SK})--(\ref{M_Jz_SK}), and the Maxwell Eqs. (\ref{eq: Maxwell_Ex})--(\ref{eq: Maxwell_Bz}) form a closed eigenvalue system. 
The state vector is $\bm{x} = \left[\bm{x}_{\perp}^\mathrm{SK}, \delta \bm{E}, \delta \bm{B} \right]^T$, and the system matrix is $\mathbf{M} = \left[\mathbf{M}_{\perp}^\mathrm{SK},\mathbf{M}_\mathrm{Maxw}\right]^T$. The subvectors are defined as
\begin{subequations}
\begin{align}
&\bm{x}_{\perp}^\mathrm{SK} = \left[
\underbrace{x_{sn}, \delta J_{\perp x}^\mathrm{SK}}_{N_{\perp x}^\mathrm{SK}},
\cdots, 
\underbrace{z_{sn}, \delta J_{\perp z}^\mathrm{SK}}_{N_{\perp z}^\mathrm{SK}}
\right],
\\
&\delta \bm{E} = \left[\delta E_x, \delta E_y, \delta E_z\right],
\quad
\delta \bm{B} = \left[\delta B_x, \delta B_y, \delta B_z\right]. 
\end{align}
\end{subequations}
Unlike the parallel propagation case, this dimension is independent of $\kappa_s$.
Thus, the hybrid plasma systems containing both SK and SM species within a unified eigenvalue framework.

\section{Benchmarks and Applications}
\label{sec4:level1}
In this section, we present several representative test cases to benchmark and validate the
BO-SK solver.

\subsection*{Case 1: Landau damping}
\begin{figure}[t]
\centering
\includegraphics[scale=0.5]{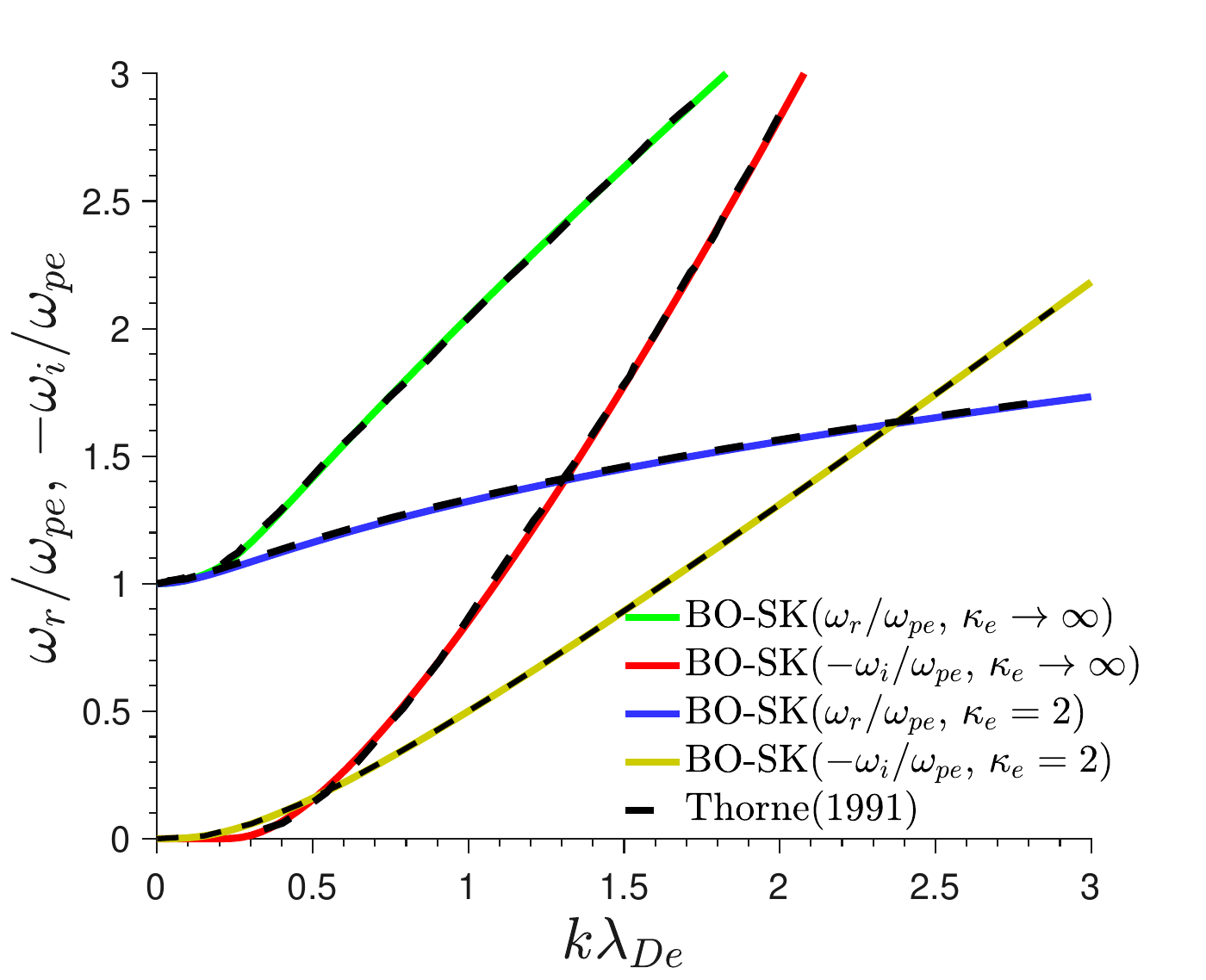}
\caption{
Normalized real frequency $\omega_r/\omega_{pe}$ and damping rate $-\omega_i/\omega_{pe}$ of electron plasma wave for the SK ($\kappa_e=2$) and SM ($\kappa_e\rightarrow\infty$) distributions. Colored solid lines represent the BO-SK results, and black dashed lines represent results from Refs. \cite{baiwei2023, Thorne1991}.
}
\label{benchmark_Torne1991Fig3}
\end{figure}

Non-Maxwellian velocity distributions with superthermal tails are commonly observed in space plasmas and affect wave-particle interactions. Figure \ref{benchmark_Torne1991Fig3} compares the normalized real frequency and damping rate of electron plasma waves for the SK ($\kappa_e=2$) and SM ($\kappa_e\rightarrow\infty$) distributions. The normalized wave number is $k \lambda_{De}$, where $\lambda_{De}=\sqrt{\tilde \theta_{\parallel e}^2/(2\omega_{pe}^2)}$ is the electron Debye length.
Using the plasma parameters of Ref. \cite{baiwei2023}, the BO-SK results agree well with previous studies reported in Refs. \cite{baiwei2023, Thorne1991}.

\subsection*{Case 2: Firehose instability} 
\begin{figure}[t]
\centering
\includegraphics[scale=0.5]{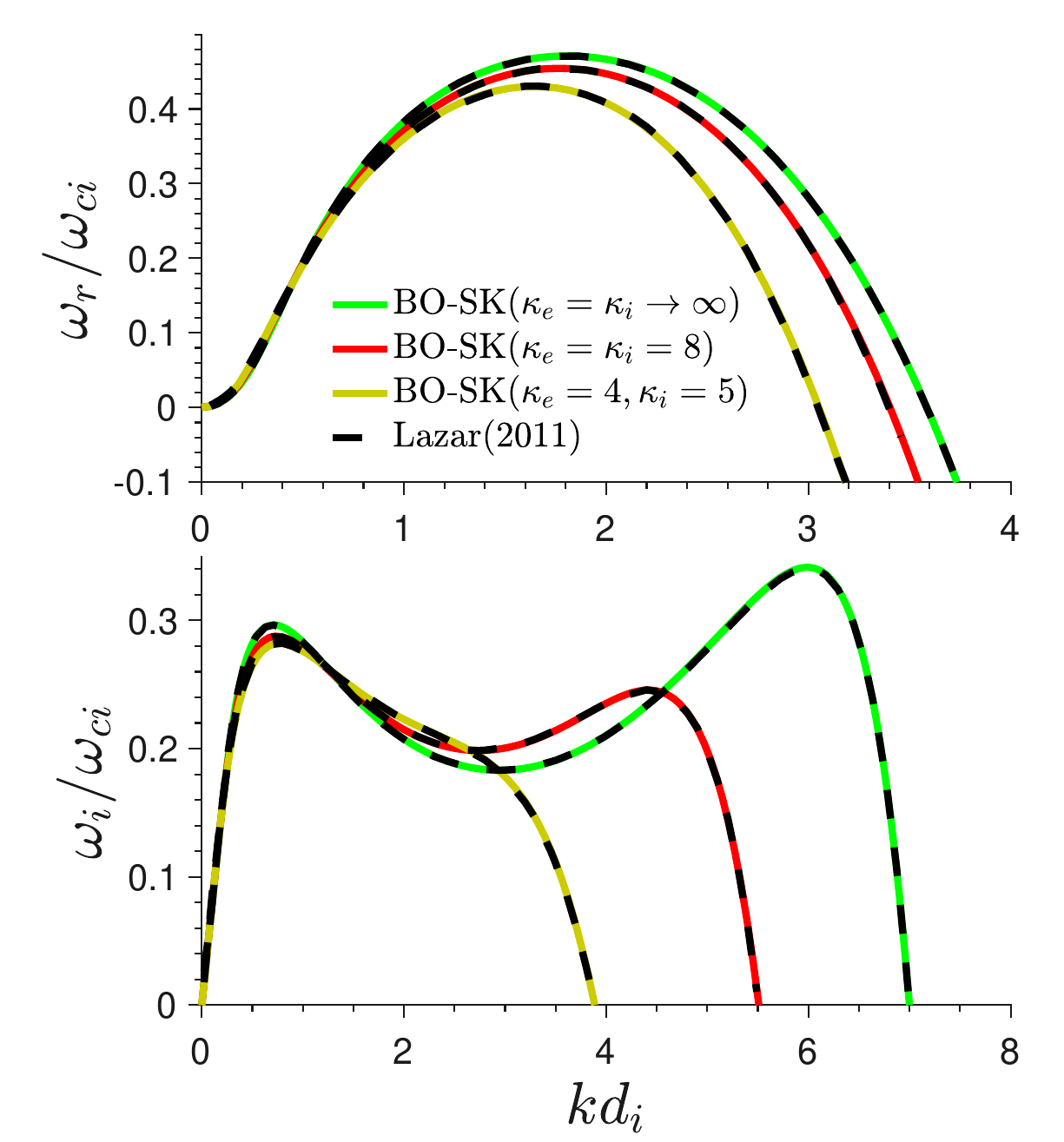}
\caption{
Normalized real frequency $\omega_r/\omega_{ci}$ (top) and growth rate $\omega_i/\omega_{ci}$ (bottom) of the PFHI  and EFHI, which occur at smaller and larger wavenumbers, respectively, for different ion and electron $\kappa$ indices. The plasma parameters are $\beta_{\parallel e}=4.0$, $\beta_{\perp e}=2.0$, $\beta_{\parallel i}=2.0$, and $\beta_{\perp i}=0.8$. Colored solid lines represent the BO-SK results, while black dashed lines represent results from Refs. \cite{Lazar2011, Astfalk2015}.
}
\label{benchmark_Lazar2011fig6}
\end{figure}

\begin{figure}[t]
\centering
\includegraphics[scale=0.43]{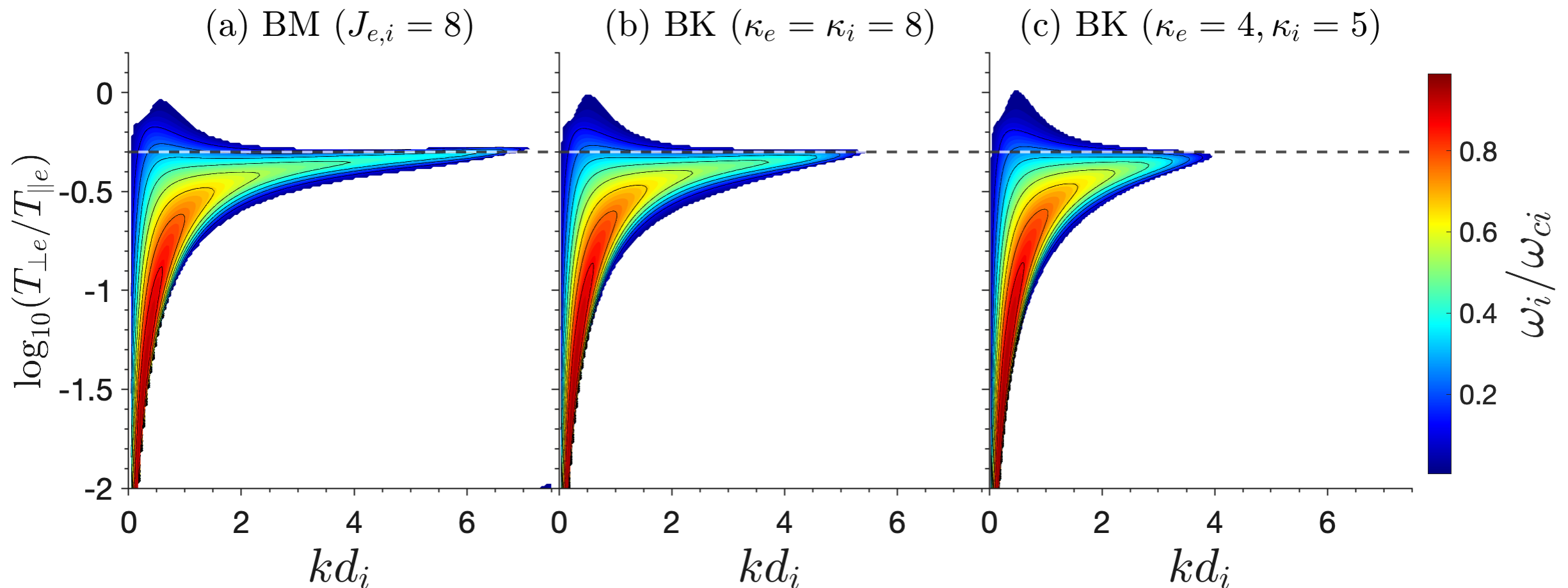}
\caption{
Contours of the normalized parallel firehose growth rate $\omega_i/\omega_{ci}$ in the $(kd_i,\log_{10}(T_{\perp e}/T_{\parallel e}))$ plane for BM ($J_{e,i}=8$) and BK ($\kappa_e=\kappa_i=8$ and $\kappa_e=4$, $\kappa_i=5$ ) distributions. The horizontal dashed line marks $T_{\perp e}/T_{\parallel e}=0.5$.
}
\label{FHI_contour}
\end{figure}

\begin{figure}[t]
\centering
\includegraphics[scale=0.5]{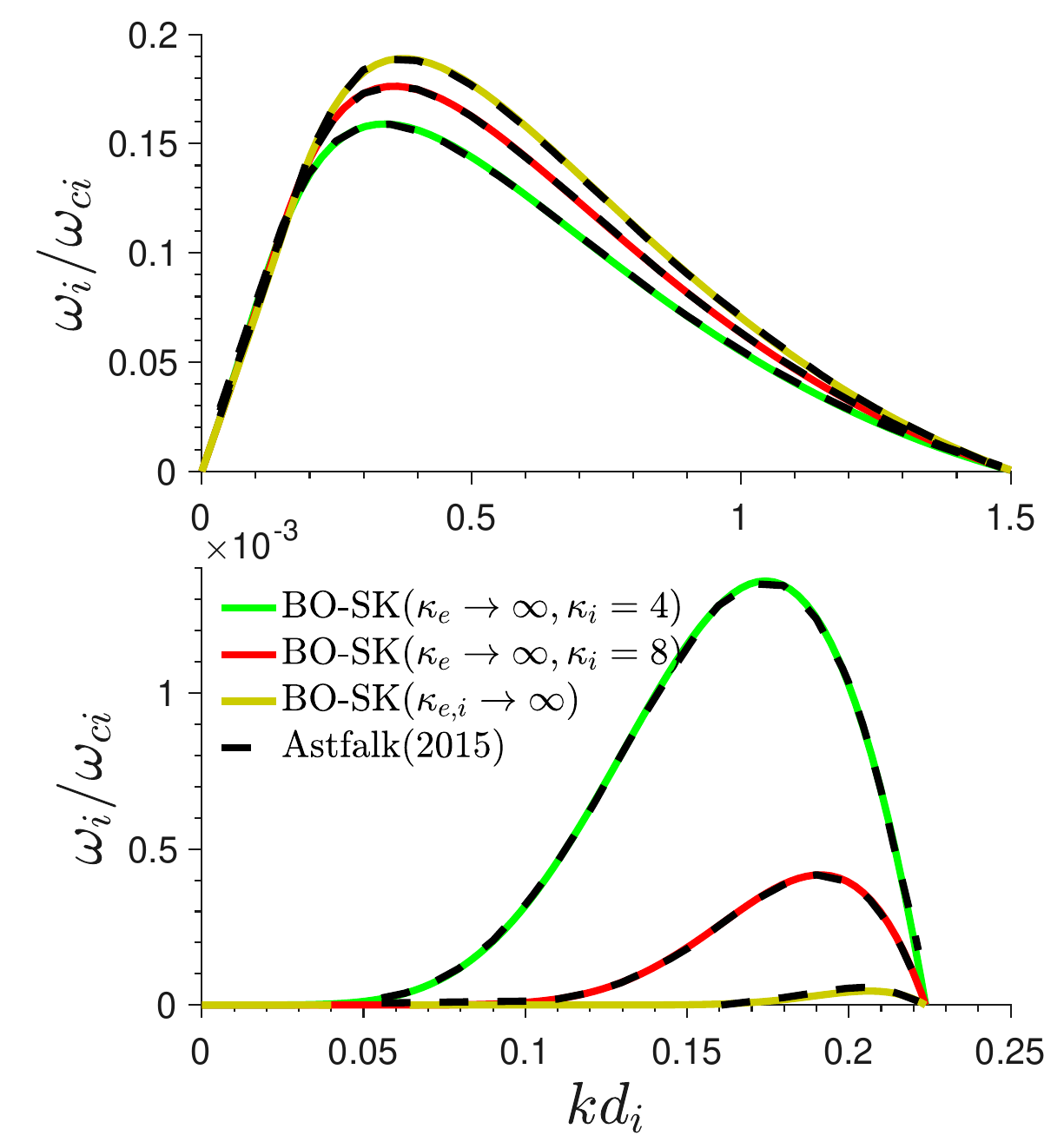}
\caption{
Normalized growth rate $\omega_i/\omega_{ci}$ of the parallel firehose instability for ion temperature anisotropies $\beta_{\perp i}/\beta_{\parallel i}=0.25$ (top) and $0.8$ (bottom), with different $\kappa_i$ indices. The electrons are isotropic and Maxwellian, with $\beta_{\parallel e}=8$. Colored solid lines represent the BO-SK results, and black dashed lines represent results from Refs. \cite{Astfalk2015, Lazar2011}.
}
\label{benchmark_Astfalk2015Fig4}
\end{figure}

Lazar et al. \cite{Lazar2011} and Astfalk et al. \cite{Astfalk2015} investigated the parallel firehose instability using BK distributions with solar wind parameters over a range of plasma $\beta$ values and $\kappa$ indices. Their results provide benchmarks for the BO-SK solver.
Figure \ref{benchmark_Lazar2011fig6} compares the normalized real frequencies and growth rates of the parallel firehose modes for different ion and electron $\kappa$ indices. The normalized wavenumber is $kd_i$, where $d_i=c/\omega_{pi}$ is the ion inertial length. The growth rate spectra exhibit two maxima, corresponding to the proton and electron firehose instabilities (PFHI and EFHI, respectively). For the parameters considered, decreasing $\kappa_e$ and $\kappa_i$ suppresses both instabilities, with a stronger reduction in the EFHI growth rate.
Figure \ref{FHI_contour} shows contours of the parallel firehose growth rate in the $(kd_i, \log_{10} (T_{\perp e}/T_{\parallel e}))$ plane for BM ($J$-pole number $J_{e,i}=8$) and BK ($\kappa_e=\kappa_i=8$, and $\kappa_e=4, \kappa_i=4$) distributions. The dashed line marks $T_{\perp e}/T_{\parallel e}=0.5$, corresponding to the parameters used in Fig. \ref{benchmark_Lazar2011fig6}. 
Figure \ref{benchmark_Astfalk2015Fig4} compares the BO-SK results with those of Astfalk et al. \cite{Astfalk2015} and Lazar et al. \cite{Lazar2011}.

\subsection*{Case 3: Electromagnetic ion cyclotron (EMIC) instability} 
\begin{figure}[t]
\centering
\includegraphics[scale=0.5]{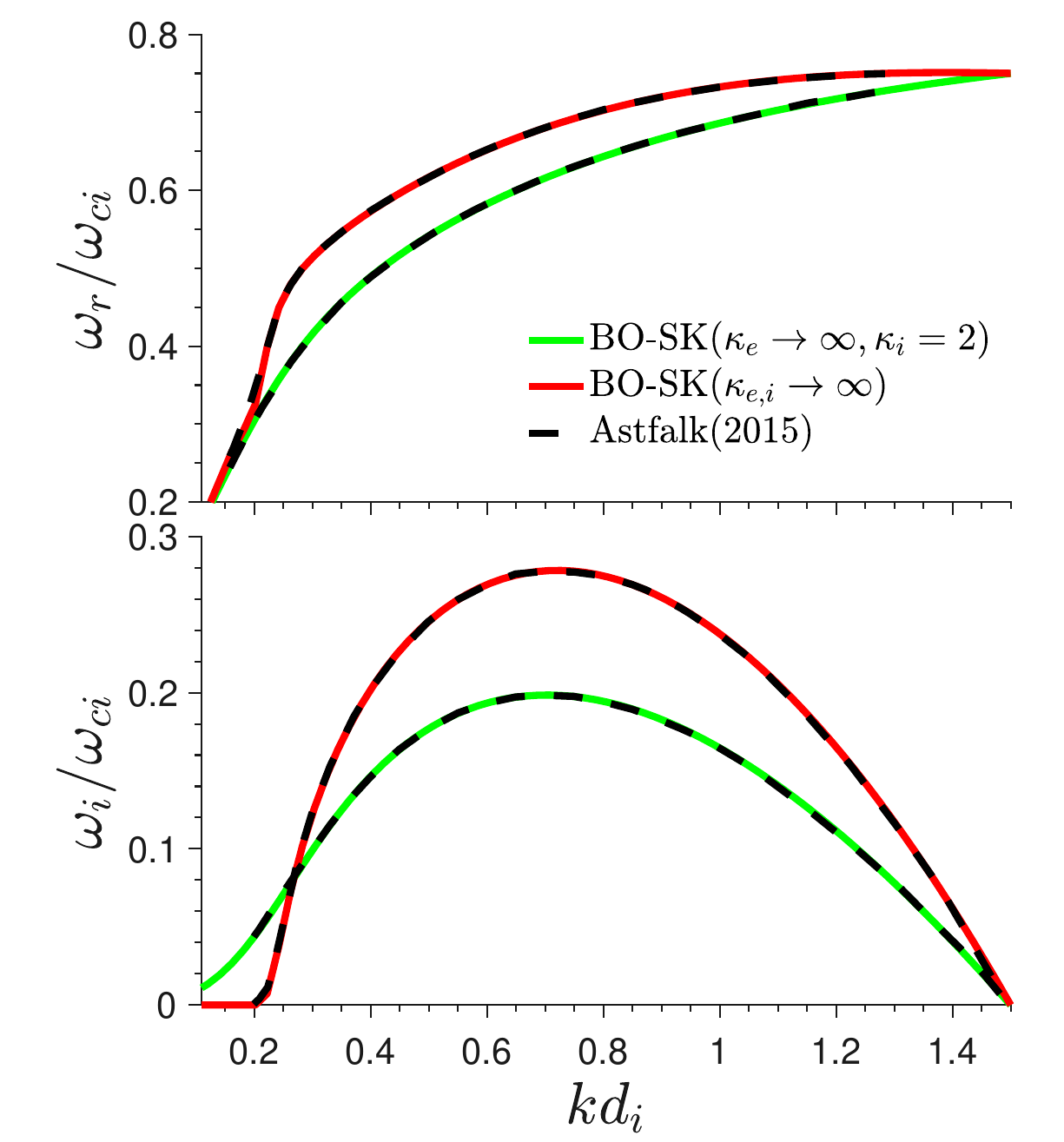}
\caption{
Normalized real frequency $\omega_r/\omega_{ci}$ (top) and growth rate $\omega_i/\omega_{ci}$ (bottom) of the EMIC instability for anisotropic ions with $\beta_{\parallel i}=1.0$, $\beta_{\perp i}=4.0$, described by BK ($\kappa_i=2$) and BM($\kappa_i\to\infty$) distributions. The electrons are isotropic and Maxwellian. Colored solid lines represent the BO-SK results, while black dashed lines represent results from Refs. \cite{Astfalk2015, Lazar2014}.
}
\label{benchmark_Astfalk2015Fig2}
\end{figure}

Lazar and Poedts \cite{Lazar2014} investigated the EMIC instability driven by ion temperature anisotropy ($T_{\perp i}>T_{\parallel i}$). Astfalk et al. \cite{Astfalk2015} subsequently reproduced their results using DSHARK. Figure \ref{benchmark_Astfalk2015Fig2} compares the BO-SK results for  BK ($\kappa_i=2$) and BM ion distributions, with isotropic BM electrons. The ion beta parameters are $\beta_{\parallel i}=1.0$ and $\beta_{\perp i}=4.0$. The BO-SK results agree well with those reported in Refs. \cite{Lazar2014, Astfalk2015}.

\subsection*{Case 4: Multispecies beam instability} 
\begin{figure}[t]
\centering
\includegraphics[scale=0.5]{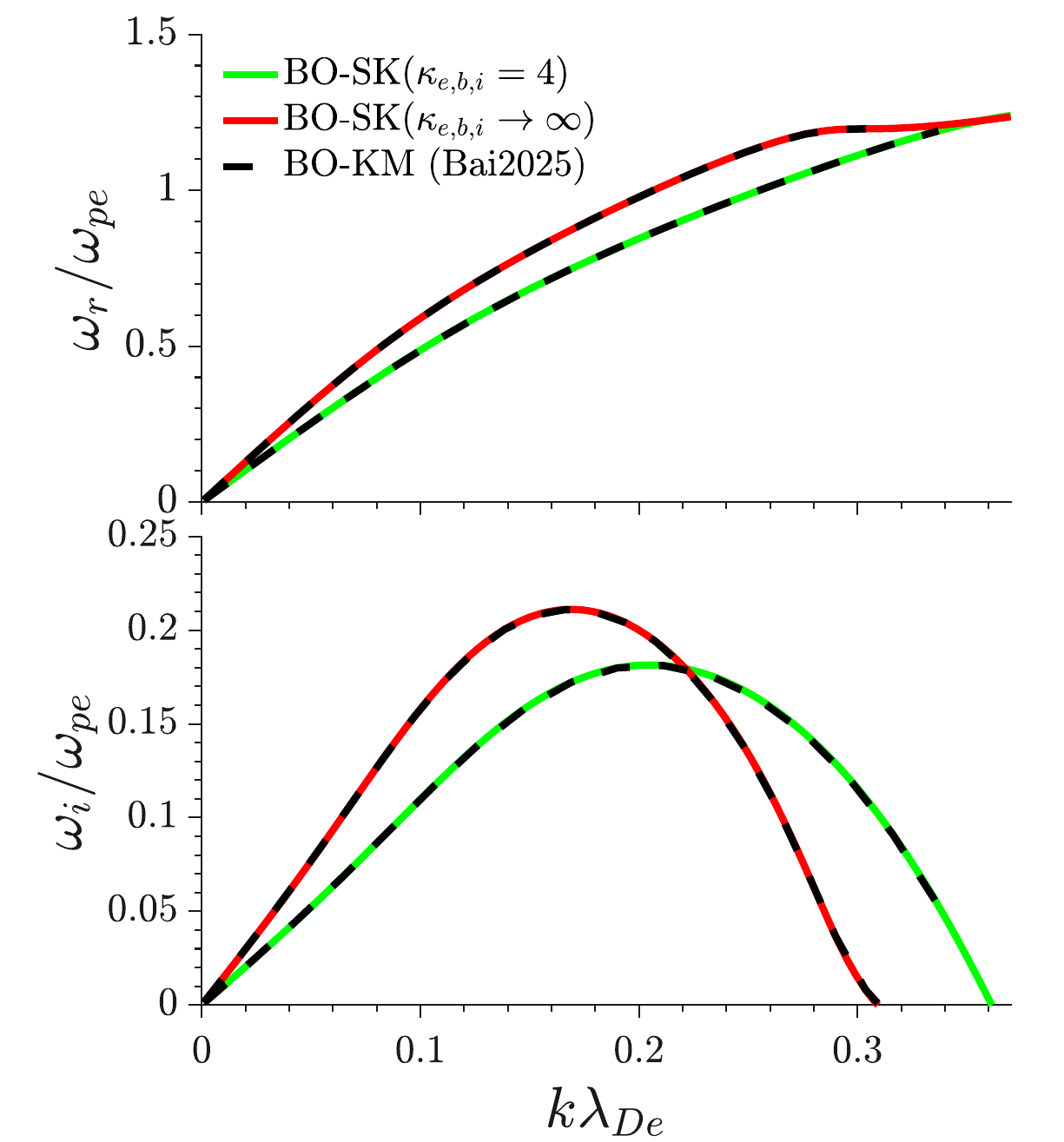}
\caption{
Comparison of the normalized real frequency $\omega_r/\omega_{pe}$ (top) and growth rate $\omega_i/\omega_{pe}$ (bottom) of the parallel propagating multispecies beam mode for BK ($\kappa_{e,b,i}=4$) and BM distributions. 
Colored solid curves represent the BO-SK results, while black dashed curves represent those obtained using the BO-KM solver \cite{bai2025}.
}
\label{Benchmark_Bai2025Fig1}
\end{figure}

The parallel propagating beam mode, discussed in Refs. \cite{baiwei2023, xie2016}, is driven by the positive slope of the distribution function on rising side of beam bump. The plasma satisfies the quasi-neutrality condition, $n_e + n_b = n_i$, where subscripts $e$, $b$, and $i$ denote the background electrons , electron beam, and background ions, respectively. The results in Fig. \ref{Benchmark_Bai2025Fig1} agree well with those obtained using the BO-KM solver \cite{bai2025}.

\begin{figure}[t]
\centering
\includegraphics[scale=0.4]{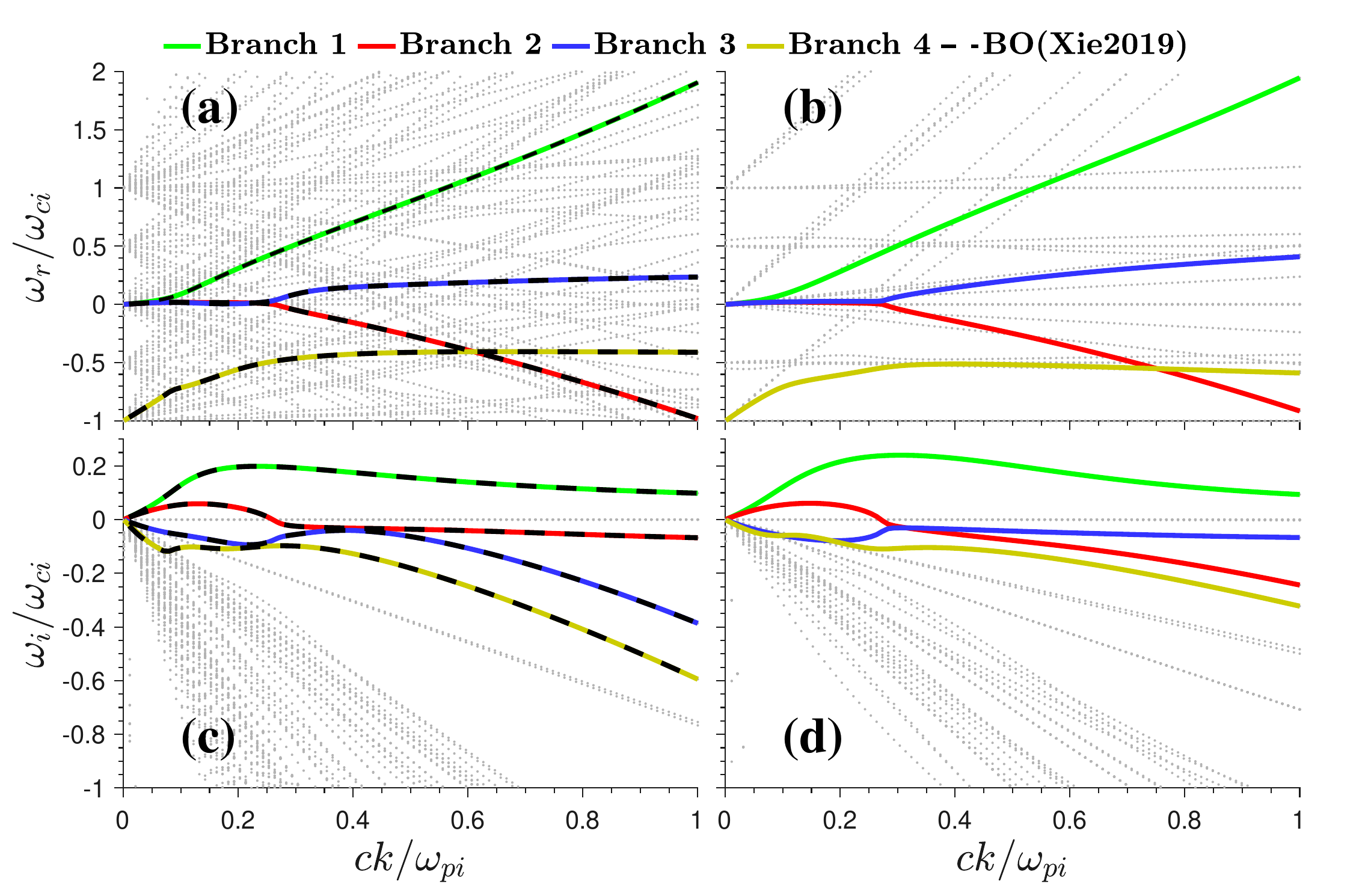}
\caption{
Normalized real frequencies (top) and growth/damping rates (bottom) of the parallel propagating multispecies beam mode for the BM (left) and BK ($\kappa=2$, right) distributions. Gray dotted curves indicate the BO-SK roots, colored solid curves represent the four branches selected by BO-SK, and black dashed curves show the corresponding BO results.
}
\label{benchmark_Xie2019BO_ReportCase3}
\end{figure}

To further benchmark the BO-SK solver, we consider a four-component plasma with parameters specified in the BO User Guide \cite{xie2019} (Typical Case 3: Parallel Multispecies Beam Mode). The plasma consists of electrons, two proton populations, and a singly charged heavy-ion population. The electrons and one proton populations are drifting. The plasma satisfies the quasi-neutrality and zero net current conditions \cite{Yu2025,Yao2023}, with a background magnetic field of $B_0=60.0$ nT. 
Figure \ref{benchmark_Xie2019BO_ReportCase3} shows the normalized real frequencies and growth/damping rates of the parallel multispecies beam mode for BM and BK ($\kappa=2$) distributions. Panels (a) and (c) show the BM results, while panels (b) and (d) show the BK results. The gray dotted curves indicate the beam-mode roots obtained by the BO-SK solver. For the BM distribution, the four branches selected by BO-SK (colored solid curves) agree well with the BO results (black dashed curves).

\subsection*{Case 5: Bernstein waves}
\begin{figure}[t]
\centering
\includegraphics[scale=0.4]{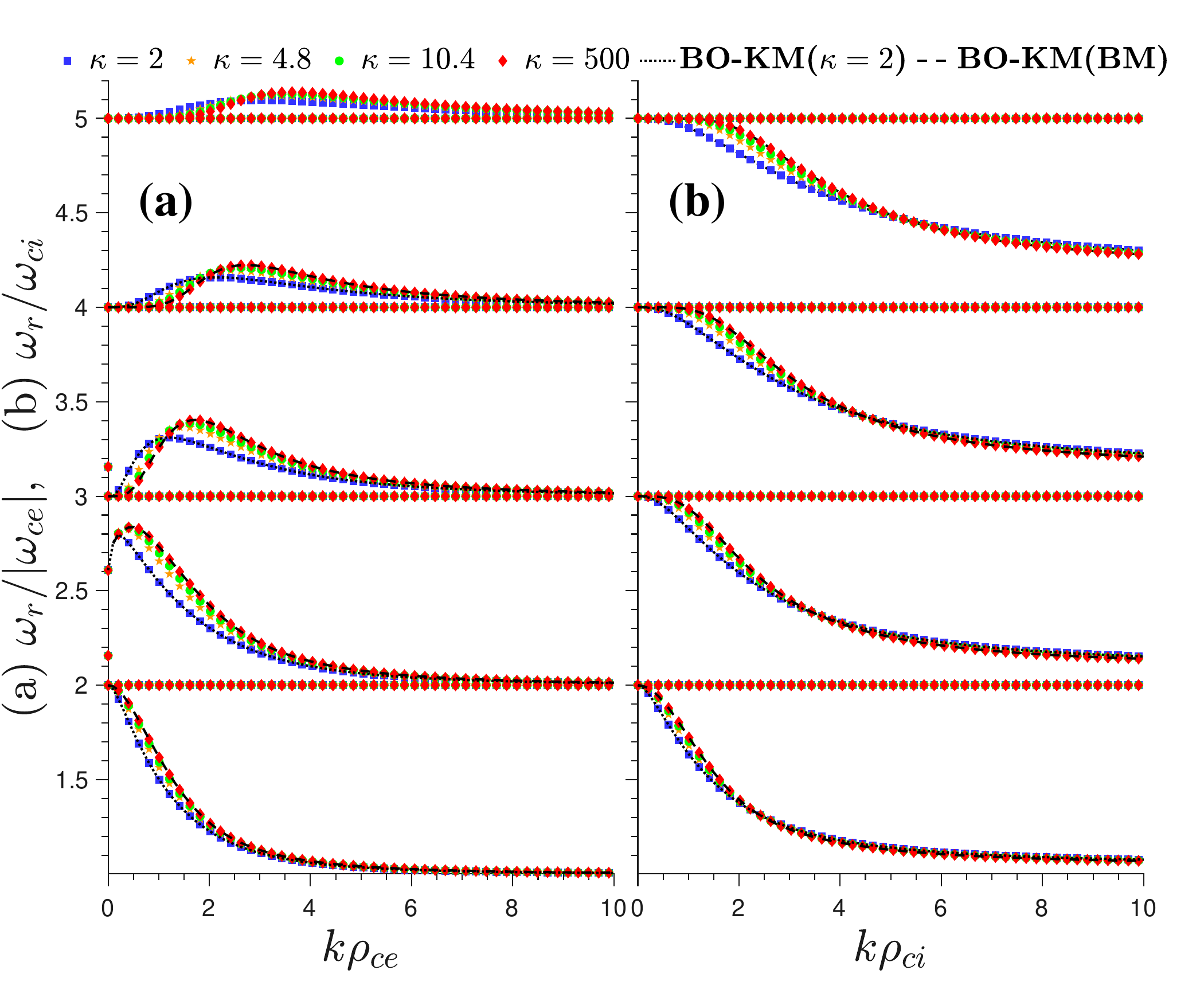}
\caption{
Normalized real frequencies of electron (a) and ion (b) Bernstein waves for perpendicular propagation with BK distributions at $\kappa=2$, 4.8, 10.4, and 500. Colored solid lines represent the BO-SK results. The BO-KM results are also shown for comparison: black dotted lines correspond to $\kappa=2$, and black dashed lines correspond to the BM.
}
\label{benchmark_BernsteinModes_wr}
\end{figure}

\begin{figure}[t]
\centering
\includegraphics[scale=0.4]{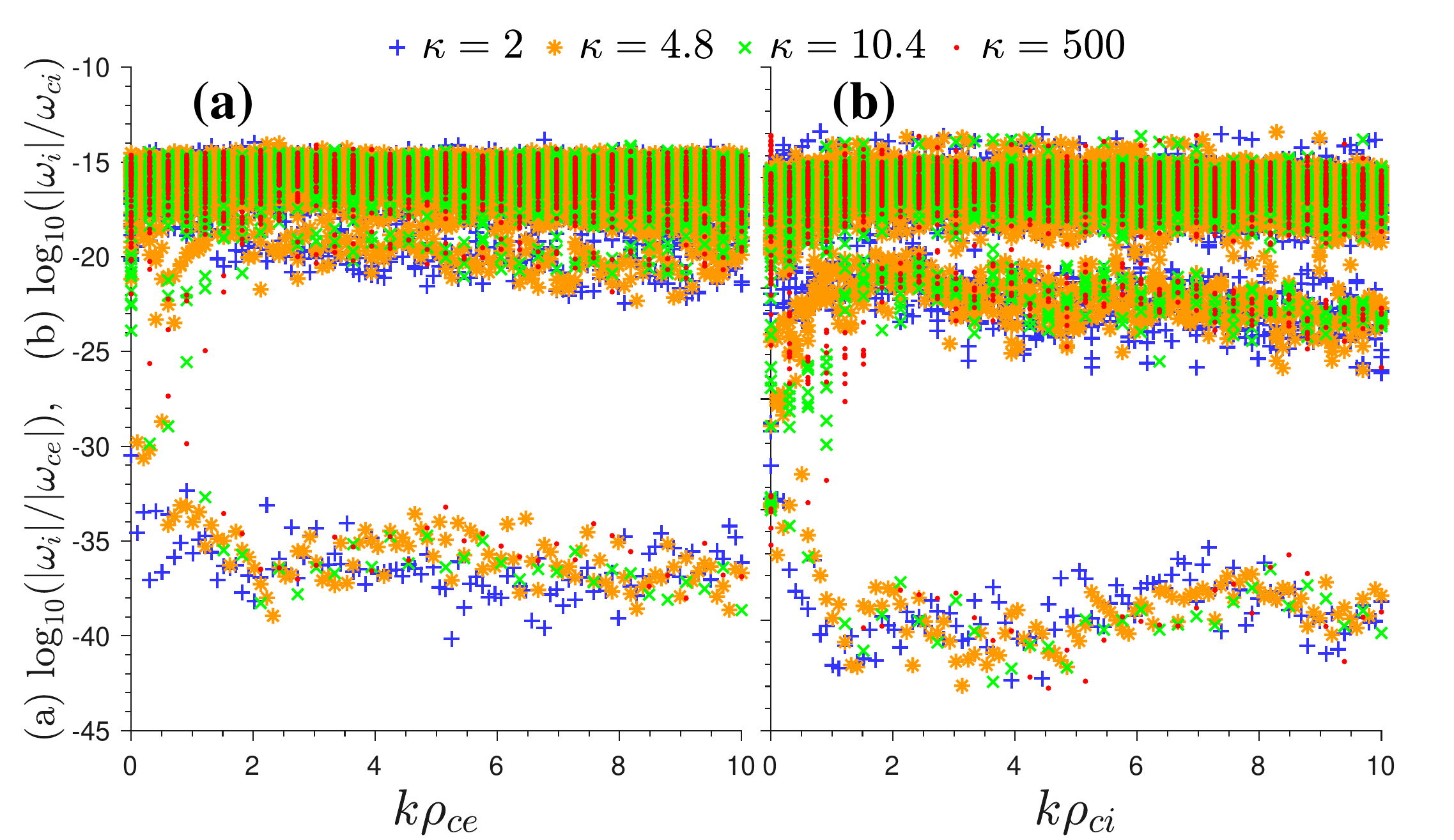}
\caption{
Normalized imaginary frequencies of electron (a) and ion (b) Bernstein waves for perpendicular propagation with BK distributions at $\kappa=2$, 4.8, 10.4, and 500.
}
\label{benchmark_BernsteinModes_wi}
\end{figure}

\begin{figure}[t]
\centering
\includegraphics[scale=0.4]{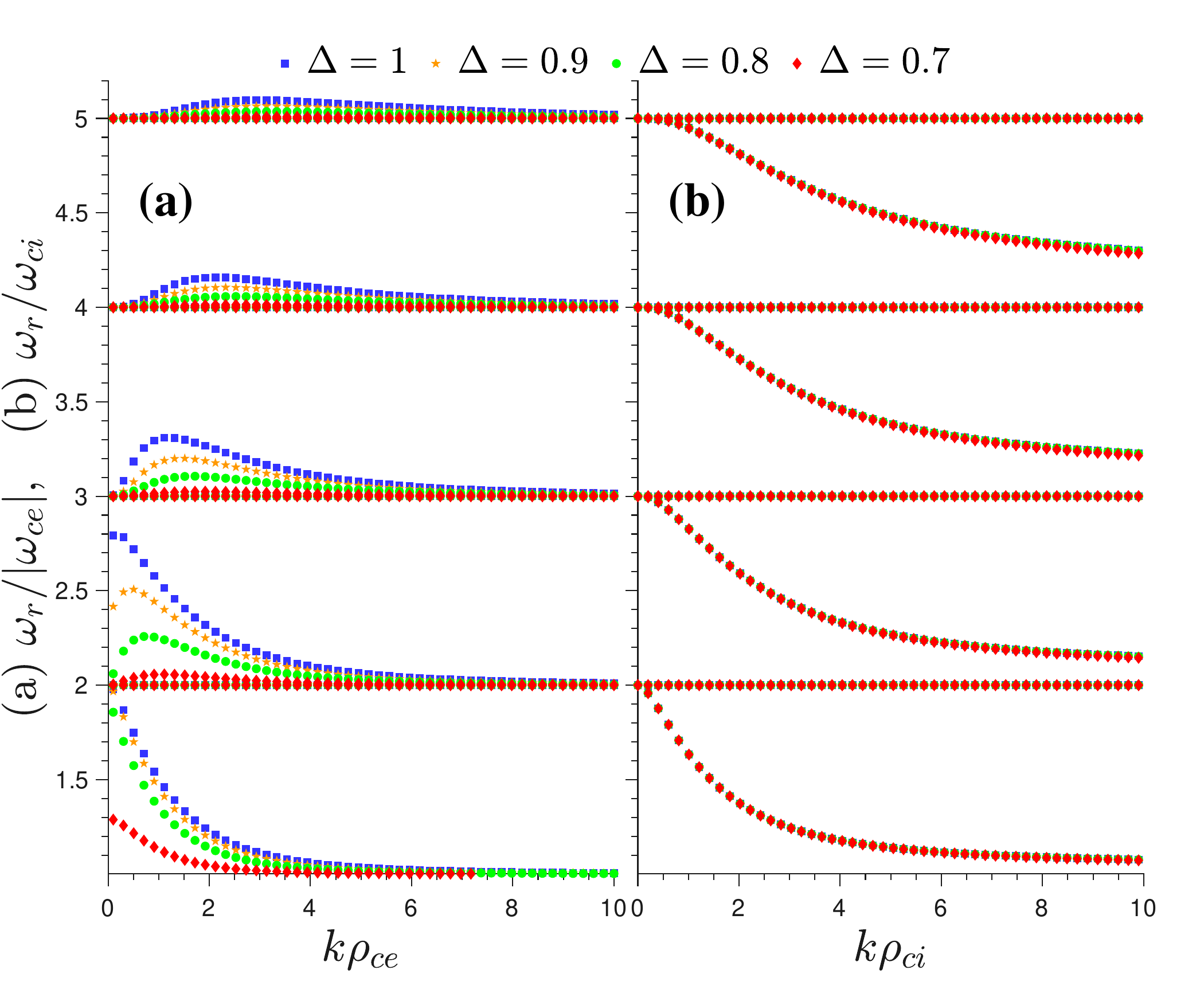}
\caption{
Normalized real frequencies of electron (a) and ion (b) Bernstein waves for perpendicular propagation with the SK distribution at $\kappa=2$ and different values of $\Delta$.
}
\label{benchmark_BernsteinModes_k2delts}
\end{figure}

Figure \ref{benchmark_BernsteinModes_wr} shows the normalized dispersion relations of perpendicularly propagating electron and ion Bernstein waves in panels (a) and (b), respectively. The normalized wavenumber is $k\rho_{cs}$, where $\rho_{cs}=\theta_{\perp s}/|\omega_{cs}|$ for electrons ($s=e$) and ions ($s=i$). BO-SK results are obtained for BK distributions with $\kappa=2$, 4.8, 10.4, and 500. The BO-SK results agree closely with the BO-KM results for $\kappa=2$ and approach the BM limit as $\kappa$ increases. The background magnetic field is $B_0=5.5\times10^{-2}$ T.
Figure \ref{benchmark_BernsteinModes_wi} shows the corresponding normalized imaginary frequencies, which are on the order of $10^{-15}$, indicating that the computed values achieve double-precision accuracy in this case.
Figure \ref{benchmark_BernsteinModes_k2delts} shows the normalized real frequencies of perpendicularly propagating electron (a) and ion (b) Bernstein waves for the SK distribution with $\kappa=2$. The electron Bernstein wave frequencies depend strongly on $\Delta$, whereas the ion Bernstein wave frequencies exhibit only weak dependence on this parameter.

\section{Summary and discussion}
\label{sec5:level1}
In this work, we have developed and validated BO-SK, a matrix eigenvalue solver for the kinetic dispersion relations of multispecies plasmas. By combining exact rational representations of the Kappa-modified plasma dispersion function and Pad\'{e} approximations of the standard plasma dispersion function, BO-SK transforms the Vlasov-Maxwell system into a linear matrix eigenvalue problem. The formulation uses three compact submatrices ($\mathbf{M}_{x}$, $\mathbf{M}_{y}$, $\mathbf{M}_{z}$), to construct the kinetic response matrix. 
BO-SK calculates both damped and unstable modes for parallel ($\bm{k}\parallel \bm{B}_0$) and perpendicular ($\bm{k} \perp \bm{B}_0$) propagation. Unlike conventional iterative root-finding methods, it does not require initial guesses, avoiding the associated dependence on initial guesses when searching for modes. Its accuracy has been assessed through benchmarks of Landau damping, firehose andEMIC, multispecies beam instabilities, and perpendicular Bernstein waves.

BO-SK is implemented in both Julia and MATLAB. Future work will extend the framework to oblique wave propagation with nonintegral $\kappa_s$ indices.

\begin{acknowledgments}
We are grateful to Jinsong Zhao and Tao Lan for their insightful discussions and valuable suggestions.
This work was supported by the Construction Project of Shanxi Key Laboratory of Mining Electrical Equipment and Intelligent Control (Grant No. 202504010932040).
\end{acknowledgments}

\section*{Data Availability Statement}
The BO-SK source code is publicly available at \url{https://github.com/baiweiphys/BOSK.jl} (Julia version) and \url{https://github.com/baiweiphys/BOSK} (MATLAB version). 
All numerical results presented in this work can be reproduced using the MATLAB case scripts.

\appendix

\section{Equivalence of the Linear Subsystems}
\label{app1}
The equivalence of the linear subsystems can be verified by rearranging Eq. (\ref{xsnlj_matrix_SK}), yielding:
\begin{eqnarray}
\label{proof_jx}
\begin{split}
\delta  J_{\parallel x}^\mathrm{SK} =& \frac{b_{x10}}{\omega} \delta E_x  
+ \sum_{sn} \sum_{l=1}^{\kappa_{\parallel s}+1}
\frac{x_{snl1}}{\omega} 
= \frac{b_{x10}}{\omega} \delta E_x 
+ \sum_{sn} \sum_{l=1}^{\kappa_{\parallel s}+1}
\frac{x_{snl2}}{\omega\left(\omega - c_{sn}\right)} 
\\
=& \cdots
= \frac{b_{x10}}{\omega} \delta E_x
+ \sum_{sn} \sum_{l=1}^{\kappa_{\parallel s}+1}
\frac{x_{snll}}{\omega\left(\omega - c_{sn}\right)^{l-1}} 
\\
=& \frac{b_{x10}}{\omega} \delta E_x
+ \sum_{sn}  \sum_{l=1}^{\kappa_{\parallel s}} 
\frac{b_{x33snl,l+1}}{\omega\left(\omega - c_{sn}\right)^{l}}\delta E_z 
\\
&+ \sum_{sn} \sum_{l=1}^{\kappa_{\parallel s}+1}  \left[
\frac{b_{x11snl} \delta E_x}{\omega\left(\omega - c_{sn}\right)^{l}}
+ \frac{b_{x21snl} \delta E_y}{\omega\left(\omega - c_{sn}\right)^{l}}
+ \frac{b_{x31snl} \delta E_z}{\omega\left(\omega - c_{sn}\right)^{l}}
+ \frac{x_{snl,l+1}}{\omega\left(\omega - c_{sn}\right)^{l}} \right]
\\
=& \frac{b_{x10}}{\omega} \delta E_x
+ \sum_{sn} \sum_{l=1}^{\kappa_{\parallel s}} 
\frac{b_{x33snl}}{\omega\left(\omega - c_{sn}\right)^{l-1}}\delta E_z 
\\
&+ \sum_{sn} \sum_{l=1}^{\kappa_{\parallel s}+1} \left[ 
\frac{b_{x11snl} \delta E_x}{\omega\left(\omega - c_{sn}\right)^{l}}
+ \frac{b_{x21snl} \delta E_y}{\omega\left(\omega - c_{sn}\right)^{l}}
+ \frac{b_{x31snl} \delta E_z}{\omega\left(\omega - c_{sn}\right)^{l}} \right]
\\
&+ \sum_{sn} \sum_{l=1}^{\kappa_{\parallel s}+1} \left[ 
\frac{b_{x12snl} \delta E_x}{\omega\left(\omega - c_{sn}\right)^{l+1}}
+ \frac{b_{x22snl} \delta E_y}{\omega\left(\omega - c_{sn}\right)^{l+1}}
+ \frac{b_{x32snl} \delta E_z}{\omega\left(\omega - c_{sn}\right)^{l+1}} \right].
\end{split}
\end{eqnarray}
Applying the same procedure to Eq. (\ref{zsnlj_matrix_SK}) yields:
\begin{eqnarray}
\label{proof_jz}
\begin{split}
\delta  J_{\parallel z}^\mathrm{SK} =& i\epsilon_0 \sum_s \omega_{ps}^2 \delta E_z  
+ \sum_{sn} \sum_{l=1}^{\kappa_{\parallel s}+1}
\frac{z_{snl1}}{\omega} 
=  i\epsilon_0 \sum_s \omega_{ps}^2 \delta E_z  
+ \sum_{sn} \sum_{l=1}^{\kappa_{\parallel s + 1}}
\frac{z_{snl2}}{\omega\left(\omega - c_{sn}\right)} 
\\
=& \cdots
=  i\epsilon_0 \sum_s \omega_{ps}^2 \delta E_z  
+ \sum_{sn} \sum_{l=1}^{\kappa_{\parallel s}+1}
\frac{z_{snll}}{\omega\left(\omega - c_{sn}\right)^{l-1}} 
\\
=&  i\epsilon_0 \sum_s \omega_{ps}^2 \delta E_z  
+ \sum_{sn}  \sum_{l=1}^{\kappa_{\parallel s}-1} 
\frac{b_{z34sn,l+2}}{\omega\left(\omega - c_{sn}\right)^{l}}\delta E_z 
\\
&+ \sum_{sn} \sum_{l=1}^{\kappa_{\parallel s}}  \left[
\frac{b_{z13sn,l+1} \delta E_x}{\omega\left(\omega - c_{sn}\right)^{l}}
+ \frac{b_{z23sn,l+1} \delta E_y}{\omega\left(\omega - c_{sn}\right)^{l}}
+ \frac{b_{z33sn,l+1} \delta E_z}{\omega\left(\omega - c_{sn}\right)^{l}} \right]
\\
&+ \sum_{sn} \sum_{l=1}^{\kappa_{\parallel s}+1}  \left[
\frac{b_{z11snl} \delta E_x}{\omega\left(\omega - c_{sn}\right)^{l}}
+ \frac{b_{z21snl} \delta E_y}{\omega\left(\omega - c_{sn}\right)^{l}}
+ \frac{b_{z31snl} \delta E_z}{\omega\left(\omega - c_{sn}\right)^{l}}
+ \frac{z_{snl,l+1}}{\omega\left(\omega - c_{sn}\right)^{l}} \right]
\\
=& i\epsilon_0 \sum_s \omega_{ps}^2 \delta E_z  
+ \sum_{sn} \sum_{l=1}^{\kappa_{\parallel s}-1} 
\frac{b_{z34sn,l+2}}{\omega\left(\omega - c_{sn}\right)^{l-1}}\delta E_z 
\\
&+ \sum_{sn} \sum_{l=1}^{\kappa_{\parallel s}}  \left[
\frac{b_{z13sn,l+1} \delta E_x}{\omega\left(\omega - c_{sn}\right)^{l}}
+ \frac{b_{z23sn,l+1} \delta E_y}{\omega\left(\omega - c_{sn}\right)^{l}}
+ \frac{b_{z33sn,l+1} \delta E_z}{\omega\left(\omega - c_{sn}\right)^{l}} \right]
\\
&+ \sum_{sn} \sum_{l=1}^{\kappa_{\parallel s}+1} \left[ 
\frac{b_{z11snl} \delta E_x}{\omega\left(\omega - c_{sn}\right)^{l}}
+ \frac{b_{z21snl} \delta E_y}{\omega\left(\omega - c_{sn}\right)^{l}}
+ \frac{b_{z31snl} \delta E_z}{\omega\left(\omega - c_{sn}\right)^{l}} \right]
\\
&+ \sum_{sn} \sum_{l=1}^{\kappa_{\parallel s}+1} \left[ 
\frac{b_{z12snl} \delta E_x}{\omega\left(\omega - c_{sn}\right)^{l+1}}
+ \frac{b_{z22snl} \delta E_y}{\omega\left(\omega - c_{sn}\right)^{l+1}}
+ \frac{b_{z32snl} \delta E_z}{\omega\left(\omega - c_{sn}\right)^{l+1}} 
\right].
\end{split}
\end{eqnarray}

\section{Useful formulas}
\label{app2}
This appendix summarizes the identities and integrals used in the derivation of the dielectric tensor.

(a) Bessel Function Summations \cite{stix1992waves,Swanson2003}
\begin{eqnarray}
\begin{cases}
\sum_{n=-\infty}^{\infty} n J_n^2 = 0, 
\quad
\sum_{n=-\infty}^{\infty} J_n J_n^{\prime} = 0, 
\quad 
\sum_{n=-\infty}^{\infty} J_n^2 = 1,
\\
\sum_{n=-\infty}^{\infty} \left(J_n^{\prime}\right)^2 = \frac{1}{2}, 
\quad
\sum_{n=-\infty}^{\infty} n^2 J_n^2(z) =  \frac{1}{2} z^2, 
\quad
\sum_{n=-\infty}^{\infty} n J_n J_n^{\prime} = 0,
\\
\sum_{n=-\infty}^{\infty} I_n(z) = \sum_{n=-\infty}^{\infty} I^{\prime}_n(z)  = \exp(z),
\quad
\sum_{n=-\infty}^{\infty} n^2 I_n(z) =  z\exp(z),
\\
\sum_{n=-\infty}^{\infty} n I_n = \sum_{n=-\infty}^{\infty} n I^{\prime}_n = 0.
\end{cases}
\end{eqnarray}

(b) Gamma Function Integrals \cite{Summers1994}
\begin{subequations}
\begin{align}
&\int_{0}^{\infty} \frac{x^{\mu-1}}{\left(p+q x^2\right)^{\nu}}dx
= \frac{\Gamma(\mu/2) \Gamma(\nu-\mu/2)}{2 \Gamma(\nu)}
\frac{1}{q^{\mu/2}} \frac{1}{p^{(\nu-\mu/2)}},
\\
&\int_{0}^{\infty} x^{\mu-1} e^{-\nu x^2} dx
= \frac{\Gamma(\mu/2) }{2 \nu^{\mu/2}}.
\end{align}
\end{subequations}

(c) Integrals involving modified Bessel functions \cite{Summers1994}
\begin{eqnarray}
\begin{cases}
\int_{0}^{\infty} x J_{n}^2(x) \exp\left(-\frac{x^2}{2\lambda} \right) d x
= \lambda \Lambda_n,
\\
\int_{0}^{\infty} x^2 J_{n}(x) J_{n}^{\prime}(x) \exp\left(-\frac{x^2}{2\lambda} \right) d x
= \lambda^2 \Lambda_n^{\prime},
\\
\int_{0}^{\infty} x^3 J_{n}^{2\prime}(x) \exp\left(-\frac{x^2}{2\lambda} \right) d x
= n^2\lambda \Lambda_n-2\lambda^3 \Lambda_n^{\prime},
\end{cases}
\end{eqnarray}
where $\lambda > 0$ and $n = 0, \pm 1, \dots$. Here, $\Lambda_n = I_n(\lambda) e^{-\lambda}$, with derivative $\Lambda_n' = (I_n' - I_n)e^{-\lambda}$, where $I_n' = \frac{1}{2}(I_{n-1} + I_{n+1})$.

\nocite{*}
\bibliography{bib/myRefs.bib}
\bibliographystyle{ans}


\end{document}